\documentclass[12pt,a4paper,fleqn]{article}
\usepackage[english]{babel}
\usepackage{float}
\usepackage[dvipsnames]{xcolor}
\usepackage{pstricks,psfrag,pst-plot}
\usepackage{amsmath}
\usepackage{amsfonts}
\usepackage{graphics}
\usepackage{epsfig}
\usepackage{latexsym}
\usepackage{upgreek}
\usepackage[colorlinks=true,allcolors=blue]{hyperref}
\usepackage[sort&compress]{natbib}
\usepackage{afterpage}
\usepackage[a4paper, margin=25mm]{geometry}
\usepackage{comment}
\usepackage{algorithm}
\usepackage{algpseudocode}
\usepackage{todonotes}
\usetikzlibrary{positioning,shadows}
\usepackage{booktabs}
\usepackage{lineno}

\hypersetup{
    pdftitle={pyLSET},
    pdfsubject={pyLSET},
    pdfauthor={H{\aa}kan Hallberg},
    pdfkeywords={Level set, Grain growth, Recrystallization, Microstructure evolution, Python, GPU computing},
    pdflang={en-US}
}

\newcommand{\bm}[1]{\mbox{\boldmath $#1$}}

\usepackage{fancyhdr}
\usepackage{multicol}
\usepackage{sectsty}

\psset{unit=1mm}

\floatstyle{ruled}
\newfloat{code}{!hptb}{lop}
\floatname{code}{Box}

\allsectionsfont{\sffamily\fontsize{12}{0}\selectfont}

\psset{unit=1mm}

\title{\bf \sffamily \Large pyLSET: an open-source Python package for level set simulations}
\author{\sffamily \large H{\aa}kan Hallberg\footnote{Corresponding author: hakan.hallberg@solid.lth.se} \\
\sffamily \normalsize Division of Solid Mechanics, Lund University, P.O. Box 118, SE-221 00 Lund, Sweden}

\date{}

\begin{document}
\maketitle

\bibliographystyle{plain}

\baselineskip 16pt
\thispagestyle{fancy}


\noindent
\rule{\textwidth}{0.2mm}
\begin{center}
\section*{Abstract}
\end{center}
\noindent
pyLSET is an open-source Python package for level set simulations of evolving interface networks in 2D and 3D, with grain boundaries in polycrystals as the primary application. Each grain, or other region, is represented by a signed distance function on a fixed Cartesian grid. The package is built on PyTorch, which means that the same code runs on CPUs and GPUs, in single or double floating point precision. pyLSET provides the main components of multi-level set modeling of microstructure evolution. These comprise signed distance construction from voxelized label maps, such as grain maps from diffraction contrast tomography, several reinitialization methods, graph coloring with dynamic recoloring to limit the memory use and interaction corrections that restore a partition of space at junctions. Interface mobility and energy can be local and anisotropic, and stored energy and prescribed velocity fields can be added as driving forces. Immobile regions can represent free surfaces, particles or inclusions. A scalar field, such as a temperature, can be solved on the same grid, with the interface properties depending on it. Simulation data can be written to various formats suitable for further processing in dedicated visualization codes. The underlying level set formulation and its implementation are detailed, and examples are provided to verify the code against analytical solutions and to illustrate its performance, including a 3D grain growth simulation with more than 30\,000 grains on a single GPU. \\

\paragraph{Keywords:} {Level set; Grain growth; Recrystallization; Microstructure evolution; Python; GPU computing} \\
\noindent
\rule{\textwidth}{0.2mm}

\section{Introduction}\label{sect_intro}
Many processes that determine the properties of polycrystalline materials, such as grain growth and recrystallization, are governed by the migration of grain boundaries (GBs). GBs meet along triple lines and at quadruple points, and the network that they form changes its topology as grains appear or disappear. Simulation of such interface networks at the mesoscale is therefore a demanding task. A range of numerical methods have been developed for this purpose, including Monte Carlo Potts models \cite{Anderson1984}, multiphase field models \cite{Krill2002,Miyoshi2017}, front tracking and vertex methods \cite{Lazar2011}, threshold dynamics \cite{Merriman1994,Elsey2009} and level set methods \cite{Merriman1994,Zhao1996,Bernacki2008,Hallberg2013c}.

The level set method, introduced by Osher and Sethian \cite{Osher1988}, represents an interface as the zero contour of a function, usually a signed distance function (SDF), that evolves on a fixed grid or mesh. The interface remains sharp. Geometric quantities such as normals and curvatures follow directly from derivatives of the level set function, and topological changes require no special treatment. Comprehensive accounts of the method are found in \cite{sethian1999level,osher2003level}. To represent a network of grains, each grain is given its own level set function and a correction step removes the voids and overlaps that appear where the functions are evolved independently \cite{Merriman1994,Zhao1996}. Following this approach, level set methods have been used to model grain growth, static and dynamic recrystallization and anisotropic GB properties, both on finite element meshes \cite{Bernacki2008,Bernacki2009,Bernacki2011,Hallberg2013c,Hallberg2014b,Scholtes2016SRX,Fausty2018,Murgas2021,LiBernacki2025} and on fixed Cartesian grids \cite{Miessen2015,Miessen2017Highly,Hallberg2019}. Level set models have also been coupled to transient temperature fields, for example to follow the recrystallization during local laser annealing \cite{Hallberg2017}. A recent review of level set modeling of microstructure evolution is given in \cite{Bernacki2024Kinetic}.

Despite this wide use, there are few openly available level set codes for interface networks, and most published studies rely on closed in-house codes. The finite element framework developed at CEMEF has been made available in the commercial software DIGIMU \cite{DeMicheli2019Digimu}. GraGLeS \cite{Miessen2015,Miessen2017Highly} is an open-source C\texttt{++} code with shared memory parallelization that gives each grain a level set function on its own local grid. GraGLeS supports wall boundaries only and its public repository does not seem to have been updated in some years. Implementations of threshold dynamics for grain growth \cite{Elsey2009,Elsey2011b} are publicly available as MATLAB codes but without a license. A recent open-source C\texttt{++} code for sharp interface microstructure evolution, the Gaussian-projected kinetics framework \cite{Linda2026}, takes another route. It stores an integer region label in each grid cell and measures the interface normal and curvature from a Gaussian smoothing of the labels, rather than evolving a level set function for each region. It includes anisotropic interface properties and couplings to stored energy, composition, temperature and elastic fields, and it runs on CPUs with shared memory parallelization. General-purpose level set libraries, such as ToolboxLS \cite{Mitchell2008Flexible} and the level set components of ITK \cite{McCormick2014Itk}, are designed for a single interface or for a few phases, rather than for a partition of space into thousands of grains.

At the same time, 3D grain maps from diffraction contrast tomography (DCT) and high-energy X-ray diffraction microscopy have made it possible to follow the evolution of individual grains in experiments \cite{ZhangJ2018,Bhattacharya2021}. Comparisons between such experiments and simulations initialized from the measured microstructures have mainly used phase field models or threshold dynamics \cite{ZhangJ2020,Peng2022Comparison}. These studies indicate that ensemble statistics are reproduced by isotropic models, while the evolution of individual grains is not, which calls for interface properties that vary from boundary to boundary. Level set methods can be initialized directly from voxelized grain maps \cite{scholtes2016phd,jaiswal2026hierarchical} and admit local and anisotropic interface properties \cite{Fausty2018,Murgas2021,Hallberg2019}, which makes them well suited for this type of investigation, provided that simulations of realistic size can be run efficiently.

This paper introduces pyLSET, available at \url{https://github.com/HHallb/pyLSET}. pyLSET is an open-source level set code entirely cast in Python and distributed under the GNU General Public License. The code is built on PyTorch \cite{paszke2019pytorch} and follows the structure and conventions of pyPFC, an open-source code for phase field crystal simulations \cite{pyPFC}. Depending on the available hardware, simulations are run on a GPU or on CPUs by changing a single parameter, and the floating point precision can be chosen to balance memory demand against accuracy. The ambition with pyLSET is to provide an efficient and accessible framework for level set simulations of interface networks, suitable for method development and teaching as well as for demanding scientific investigations. To the author's knowledge, no openly available level set code provides the combination of capabilities offered by pyLSET, which includes a choice of boundary conditions, interface evolution in the presence of external velocity fields or bounded by immobile interfaces, local and anisotropic interface properties, initialization from 3D voxel data or CAD-style geometries and execution on GPUs. It should be noted that threshold dynamics codes have reached larger numbers of grains on CPUs \cite{Elsey2009,Elsey2011b}. The intended strengths of pyLSET therefore lie in the generality of the driving forces and interface properties that can be considered, in the efficient GPU execution and in the ease of use, rather than in the number of grains alone. pyLSET is easy to install as it does not require building pyLSET-specific native extensions and benefits from convenient access to the rich Python ecosystem.

The level set formulation is summarized in Section~\ref{sect_formulation}. The architecture of pyLSET and the numerical methods implemented are discussed in Section~\ref{sect_architecture}. Tools for pre-processing and for data transfer are presented in Sections~\ref{sect_pre} and \ref{sect_io}, respectively. Examples that verify the implementation against analytical solutions and illustrate its performance are presented in Section~\ref{sect_examples}. All examples are available as Jupyter notebooks or Python scripts in the pyLSET repository and can be used as templates for further customized simulations. Concluding remarks and planned developments of pyLSET are given in Section~\ref{sect_conclusions}.

\section{Level set formulation}\label{sect_formulation}

\subsection{Representation of interface networks}
Consider a domain partitioned into $N$ regions $\Omega_i$, $i = 1, \ldots, N$, such as the grains of a polycrystal. Each region is represented by a level set function $\phi_i(\bm{x},t)$, where $\bm{x}$ denotes the spatial coordinates and $t$ the time. In pyLSET, $\phi_i$ is an SDF to the boundary $\Gamma_i$ of $\Omega_i$, positive inside $\Omega_i$, zero on $\Gamma_i$ and negative outside. With this convention, the outward unit normal and the curvature of $\Gamma_i$ are given by
\begin{equation}
	\hat{\bm{n}}_{i} = -\frac{\nabla\phi_{i}}{|\nabla\phi_{i}|}
	\quad \text{and} \quad
	\kappa_{i} = \nabla\cdot\hat{\bm{n}}_{i} = -\nabla\cdot\frac{\nabla\phi_{i}}{|\nabla\phi_{i}|} ,
	\label{eq_normal_curvature}
\end{equation}
respectively. The curvature $\kappa_{i}$ is the sum of the principal curvatures and is positive for a convex region. For an SDF, $|\nabla\phi_{i}| = 1$ and the curvature reduces to $\kappa_{i} = -\Delta\phi_{i}$. It can be noted that much of the numerical literature on level set methods uses the opposite sign convention for $\phi$, and expressions taken from there must be checked accordingly.

An interface that moves with the outward normal speed $v$ is followed by the level set equation
\begin{equation}
	\frac{\partial\phi_{i}}{\partial t} = v\,|\nabla\phi_{i}| ,
	\label{eq_levelset}
\end{equation}
cf. \cite{Osher1988,osher2003level}. The motion of the zero contour does not depend on the particular level set function chosen to embed it \cite{evans1991motion}. This is what permits the level set function to be reset to an SDF, i.e. reinitialized, at any time without changing the interface position, as discussed further in Section~\ref{sect_reinit}.

\subsection{Interface kinetics}
The normal velocity of the interface between region $a$ and a neighboring region $b$ is taken as
\begin{equation}
	v = \mu \left( -\gamma\kappa_{a} + E_{b} - E_{a} \right)
	\label{eq_velocity}
\end{equation}
where $\mu$ is the interface mobility, $\gamma$ the interface energy and $E_{a}$ and $E_{b}$ are the energies per unit volume in the two regions. A positive $v$ means that region $a$ grows. The first term on the right-hand side of eq.~\eqref{eq_velocity} gives curvature-driven motion \cite{Mullins1956}, which makes a convex region shrink, while the second term makes a region grow into neighbors with a higher energy, as in recrystallization. Inserting the curvature part of eq.~\eqref{eq_velocity} into eq.~\eqref{eq_levelset} gives the curvature flow equation
\begin{equation}
	\frac{\partial\phi_{i}}{\partial t} = \mu\gamma\,|\nabla\phi_{i}|\,\nabla\cdot\frac{\nabla\phi_{i}}{|\nabla\phi_{i}|} ,
	\label{eq_curvature_flow}
\end{equation}
which for an SDF reduces to the diffusion equation $\partial\phi_{i}/\partial t = \mu\gamma\Delta\phi_{i}$ \cite{osher2003level,Bernacki2011}. The two forms are equal only as long as $|\nabla\phi_i| = 1$, which is not maintained by the evolution itself. The consequences of this are discussed in Section~\ref{sect_discretization}.

In addition to the normal motion in eq.~\eqref{eq_velocity}, the interfaces can be carried by a prescribed velocity field $\bm{u}(\bm{x},t)$. Collecting all contributions, each mobile level set function evolves according to
\begin{equation}
	\frac{\partial\phi_{i}}{\partial t} + \bm{u}\cdot\nabla\phi_{i} = \mu\gamma\,|\nabla\phi_{i}|\,\nabla\cdot\frac{\nabla\phi_{i}}{|\nabla\phi_{i}|} + \mu\left(E_{b} - E_{a}\right)|\nabla\phi_{i}| + S_{i}
	\label{eq_evolution}
\end{equation}
where $a = i$ and $b$ is the neighboring region in the stored energy term, and $S_{i}$ is an optional source term that enforces the partition of space at junctions, as detailed in Section~\ref{sect_correction}. The terms in eq.~\eqref{eq_evolution} are evaluated separately in pyLSET and any of them can be omitted. With $\mu = 0$, for example, the interfaces are only advected by $\bm{u}$.

\subsection{Multiple junctions and interaction correction}\label{sect_correction}
Where three or more regions meet, the level set functions evolved independently by eq.~\eqref{eq_evolution} no longer define a partition of space, and voids and overlaps appear in the vicinity of the junctions \cite{Merriman1994,sethian1999level}. A correction step is therefore needed. pyLSET provides two types of corrections, projections applied at regular intervals and source terms applied within each time step.

The projection of Merriman, Bence and Osher \cite{Merriman1994} replaces each level set function according to
\begin{equation}
	\phi_{i} \leftarrow \frac{1}{2}\left( \phi_{i} - \max_{j\neq i}\phi_{j} \right) ,
	\label{eq_mbo}
\end{equation}
which places each interface midway between the predicted positions of the two regions that it separates (``MBO'' in pyLSET). An alternative projection, proposed in \cite{Losasso2006}, subtracts the mean of the two largest values at each point from all functions and gives the same zero contours (``Losasso'' in pyLSET). Both projections give $120^{\circ}$ junctions for equal interface energies, provided that all level set functions are SDFs when the correction is applied \cite{EsedogluRuuthTsai2010}. In pyLSET, the projections are therefore preceded by a reinitialization step.

The source term corrections (``Source'' in pyLSET) add
\begin{equation}
	S_{i} = -w_{i}\,\Lambda \left( \sum_{j} H(\phi_{j}) - 1 \right)
	\label{eq_source}
\end{equation}
to eq.~\eqref{eq_evolution}, where $H$ is a smoothed Heaviside function, so that voids ($\sum_{j} H < 1$) make all regions grow and overlaps ($\sum_{j} H > 1$) make them shrink. With a single global multiplier, evaluated from the previous step, and $w_{i} = 1$, eq.~\eqref{eq_source} corresponds to the variational formulation of Zhao et al. \cite{Zhao1996}, as also used in \cite{Hallberg2019}. Following Li and Bernacki \cite{LiBernacki2025}, the amplitude can instead be taken as $\Lambda = s\sqrt{\mu\gamma/\Delta t}$, where $\Delta t$ is the time step and $s$ a scale factor, with per-region weights $w_{i}$.

For unequal interface energies, a level set function only carries the energies of its own interfaces, and the energy of the opposite boundary at a junction does not enter its evolution. Consequently, both projections and a source term with uniform weights give junction angles close to those of equal energies \cite{Murgas2021}. In pyLSET, this is addressed by setting the weights in eq.~\eqref{eq_source} near junctions from the local interface energies. For a junction between regions $a$, $b$ and $c$, each region is given the energy $e_{a} = (\gamma_{ab} + \gamma_{ac} - \gamma_{bc})/2$ \cite{Zhao1996}, and the weights are taken as $w_{a} = \bar{e}/e_{a}$, with $\bar{e}$ denoting the mean of $e_{a}$, $e_{b}$ and $e_{c}$. For a T-junction this reproduces the weight ratio $1/(2\beta - 1)$ derived in \cite{LiBernacki2025}, where $\beta$ is the ratio between the energies of the two boundaries. The weights are blended to unity with the distance from the junction. The accuracy of this approach is examined in Section~\ref{sect_ex_tj}.

\subsection{Local and anisotropic interface properties}\label{sect_properties}
The interface mobility $\mu$ and energy $\gamma$ in eq.~\eqref{eq_evolution} can be constants, fields of local values or functions $f(a, b, \hat{\bm{n}})$ of the two regions on either side of an interface and the interface normal. Functions must be symmetric, i.e. $f(a,b,\hat{\bm{n}}) = f(b,a,-\hat{\bm{n}})$. This permits, for example, misorientation-dependent properties based on the orientations of the adjacent grains, such as a Read--Shockley energy or a sigmoidal mobility. Following \cite{Fausty2018,Murgas2021,Bernacki2024Kinetic}, pyLSET provides three ways in which a spatially varying energy enters eq.~\eqref{eq_evolution}. In the heterogeneous form, the curvature term is multiplied by the local value of $\mu\gamma$. The gradient form adds the term $-\mu\nabla\gamma\cdot\nabla\phi_{i}$ \cite{Fausty2018}, which acts where the energy varies, i.e. near junctions. The stiffness form replaces $\gamma$ by the interface stiffness, which gives the weighted curvature flow of inclination-dependent energies, including the torque contribution \cite{Herring1951}. In 2D, the stiffness is $\gamma + \gamma''$, where the prime denotes differentiation with respect to the inclination angle. In 3D, it is the tensor $\bm{\Gamma} = \gamma\bm{P} + \nabla_{\hat{\bm{n}}}\nabla_{\hat{\bm{n}}}\gamma$ on the tangent plane, where $\bm{P} = \bm{I} - \hat{\bm{n}}\otimes\hat{\bm{n}}$ and the Hessian is taken on the unit sphere of normals, and the normal velocity becomes $v = \mu\bm{\Gamma}:\bm{K}$. Here, $\bm{K} = -\bm{P}(\nabla\hat{\bm{n}})\bm{P} = \bm{P}\bm{H}\bm{P}/|\nabla\phi_{i}|$ is the curvature tensor with the sign convention of eq.~\eqref{eq_velocity}, where $\bm{H}$ is the Hessian of $\phi_{i}$. Its trace is $-\kappa_{i}$, so that an isotropic energy, for which $\bm{\Gamma} = \gamma\bm{P}$, gives $v = -\mu\gamma\kappa_{i}$, the curvature part of eq.~\eqref{eq_velocity}. For a smooth energy, $\bm{\Gamma}:\bm{K}$ equals minus the surface divergence of the Cahn--Hoffman vector $\bm{\xi} = \gamma\hat{\bm{n}} + \nabla_{\hat{\bm{n}}}\gamma$ \cite{Hoffman1972,Cahn1974}, that is minus the weighted mean curvature. The Hessian is found by central differences of the energy function along great circles through the normal at the interface points, and the components of $\bm{\Gamma}$ are extended to the grid in the same way as the energy. With eq.~\eqref{eq_levelset}, the level set equation then contains the term $\mu\bm{\Gamma}:(\bm{P}\bm{H}\bm{P})$ in place of the curvature term, with $\bm{P}$ evaluated from the current $\phi_{i}$ at every time step. Where the stiffness is negative and the problem becomes ill-posed, it is limited to a small positive value and the user is notified. The 3D form is verified with the cubic energy $\gamma = 1 + \varepsilon(\hat{n}_{x}^{4} + \hat{n}_{y}^{4} + \hat{n}_{z}^{4})$ and the mobility $\mu = \gamma$, for which a Wulff shape of size $r$ has the weighted mean curvature $2/r$ and shrinks self-similarly with $r^{2} = r_{0}^{2} - 4t$ \cite{Taylor1992}. On a $96^{3}$ grid with $\varepsilon = 0.2$ and $r_{0} = 28$, the rate of change of $r^{2}$ obtained from the enclosed volume was within 0.3\% of the exact value, and the shape deviated from the Wulff shape by less than 0.06\% down to $r = 14$, both with the cubic axes along the grid axes and rotated away from them. With the heterogeneous form, the shape instead deviated by 4\%.

To evaluate the property functions, the regions on either side of the interface must be identified at each grid point near an interface. In pyLSET, this is done as in \cite{Hallberg2019}. Among the level set functions present at a point, the neighbor is the one whose normal is most nearly opposite to the normal of the region itself. This identification works unchanged at triple lines and quadruple points.
The interface normal passed to the property functions is that of $\phi_{a} - \phi_{b}$, so that both sides of an interface see the same normal. In 3D, grain orientations are given as rotation matrices and pyLSET provides the orientations of the two grains at each interface point in a frame where the boundary normal is a coordinate axis. This is the input of GB energy functions such as GB5DOF for FCC metals \cite{Bulatov2014} and uGBE for BCC metals \cite{chirayutthanasak2024universal}, which can thereby be used directly as interface energy functions. Since the functions are evaluated at all interface points at once, they can also be evaluated on the GPU without transfer of data to the host.

\section{pyLSET architecture}\label{sect_architecture}
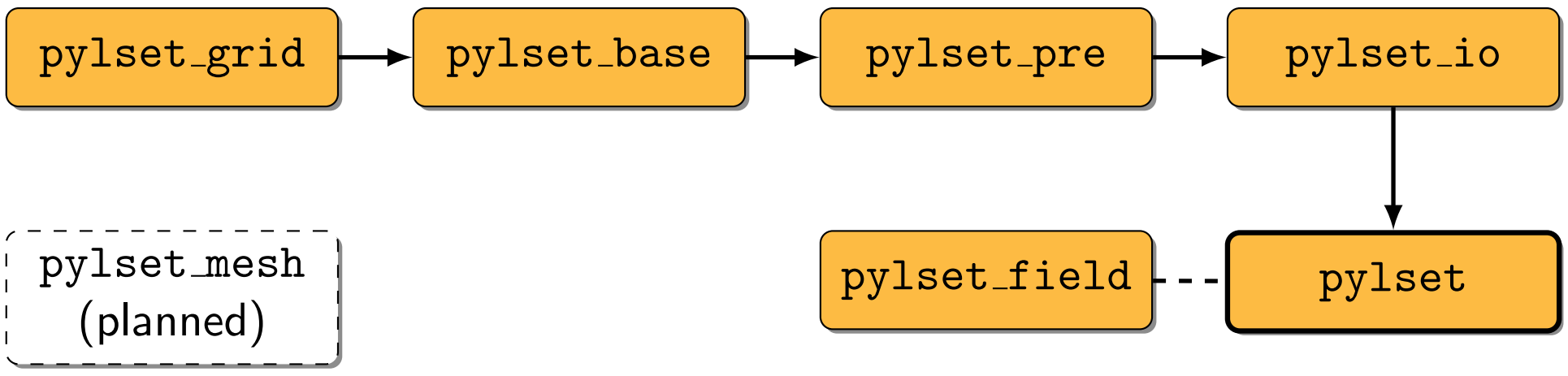
\begin{figure}[tp!]
	\centering
	\begin{tikzpicture}[node distance=6mm, every node/.style={font=\sffamily\small}]
		\tikzstyle{cls}=[draw, rounded corners=1mm, minimum width=27mm, minimum height=8mm, align=center,
		fill=Dandelion, drop shadow={shadow xshift=1pt, shadow yshift=-1pt, fill=black!45, opacity=1}]
		\tikzstyle{arr}=[-latex, line width=1pt]
		\node[cls] (grid) {\texttt{pylset\_grid}};
		\node[cls, right=of grid] (base) {\texttt{pylset\_base}};
		\node[cls, right=of base] (pre) {\texttt{pylset\_pre}};
		\node[cls, right=of pre] (io) {\texttt{pylset\_io}};
		\node[cls, below=10mm of io, very thick] (main) {\texttt{pylset}};
		\node[cls, fill=white, dashed, below=10mm of grid] (mesh) {\texttt{pylset\_mesh}\\(planned)};
		\node[cls, below=10mm of pre] (field) {\texttt{pylset\_field}};
		
		\draw[arr] (grid) -- (base);
		\draw[arr] (base) -- (pre);
		\draw[arr] (pre) -- (io);
		\draw[arr] (io) -- (main);
		\draw[dashed, line width=1pt] (field) -- (main);
	\end{tikzpicture}
	\caption{Software architecture of pyLSET, showing the inheritance hierarchy of the main classes. The arrows point from a class to the class that inherits it. The class \texttt{pylset\_mesh}, reserved for a finite element discretization, is not yet part of the inheritance chain. The class \texttt{pylset\_field} is not part of the chain either. Its objects are held by the main class (dashed line).}
	\label{fig_classes}
\end{figure}

pyLSET has an object-oriented design, in which the functionality is divided among a number of classes that form an inheritance chain, as illustrated in Fig.~\ref{fig_classes}. The class \texttt{pylset\_grid} defines the Cartesian grid, i.e. the number of grid points, the grid spacing and the boundary condition along each coordinate axis. This class is inherited by \texttt{pylset\_base}, which holds the handling of devices and floating point precision and the finite difference operators. The class \texttt{pylset\_pre}, discussed in Section~\ref{sect_pre}, holds methods for setting up level set models, and \texttt{pylset\_io}, discussed in Section~\ref{sect_io}, provides methods for data transfer. The main class \texttt{pylset} holds the time integration, reinitialization, interaction correction and bookkeeping of the regions. A class \texttt{pylset\_mesh} is reserved for a finite element discretization, which is planned for future versions of pyLSET. Scalar fields, such as temperature, are represented by objects of \texttt{setup\_field} in the module \texttt{pylset\_field}. The main \texttt{pylset} object holds these fields, which use its grid, device and precision, see Section~\ref{sect_field}. The grid definition, the numerical operators, the model setup, the data transfer and the solver are thereby kept in separate layers, each with a well-defined role, and a simulation is represented by a single object that holds the level set fields together with the methods that act on them.

A simulation is set up by instantiating the main class with a configuration dictionary, in which all parameters default to typical values, as also done in pyPFC \cite{pyPFC}. A minimal simulation of grain growth in a 2D polycrystal is provided in Box~\ref{box_01}. In this example, the first two arguments give the domain size and the number of grid points along each axis. The dimensionality of the problem, 2D or 3D, follows from the length of these lists. The time step is set automatically from the stability limits discussed in Section~\ref{sect_discretization}, unless given by the user. For details on the individual class methods and their arguments, the reader is referred to the documentation in the pyLSET repository.

\begin{code}[tb!]
	\caption{A minimal pyLSET example of 2D grain growth.}\label{box_01}
\begin{verbatim}
import pylset
sim = pylset.setup_simulation([128.0, 128.0], [128, 128],
                              device_type='GPU', use_coloring=True)
labels = sim.do_voronoi_labels(60, seed=7)
sim.set_phi(sim.do_sdf(labels))
for step in range(1, 2001):
    sim.do_step_update()
    if step % 20 == 0:
        sim.do_reinitialization()
        sim.do_interaction_correction()
        sim.do_reinitialization()
        sim.do_recoloring()
\end{verbatim}
\end{code}        
Since pyLSET targets GPUs, memory use is a major concern in its development. In the first version of pyLSET, level set functions are stored as dense arrays on the full grid. To reduce the number of such arrays, regions that are not neighbors can share one level set field, as discussed in Section~\ref{sect_coloring}. Fields are processed in batches of a size chosen to bound the temporary memory, and the finite difference stencils are evaluated from padded copies of the fields so that neighbor values are views rather than new arrays. The most expensive operations, the curvature term, the advection term and the iterations of the reinitialization, can optionally be compiled by \texttt{torch.compile} \cite{ansel2024pytorch}. This fuses the arithmetic of each operation into a few GPU kernels and reduces both the run time and the temporary memory. Switching from double to single floating point precision halves the memory required to store the fields. The reinitialization can optionally be restricted to blocks of $8^3$ grid points within reach of the interfaces. On a $256^{3}$ grid with 40 fields in single precision, this was found to be 1.6 times faster than the iteration on the full fields when 13\% of the blocks were active, but slower when 32\% were active, since the stencils on the full fields already run close to the memory bandwidth of the GPU. The full fields are therefore used automatically when more than a fifth of the blocks are active.

\subsection{Spatial discretization and time integration}\label{sect_discretization}
Eq.~\eqref{eq_evolution} is discretized with finite differences on a Cartesian grid with values stored at the cell centers. Periodic or mirror boundary conditions can be set independently along each coordinate axis. Mirror conditions reflect the fields about the domain faces, which corresponds to a homogeneous Neumann condition, and interfaces then meet the domain faces at right angles.

The curvature term in eq.~\eqref{eq_evolution} is evaluated with second-order central differences. Two forms are provided. The full form evaluates
\begin{equation}
	|\nabla\phi|\,\nabla\cdot\frac{\nabla\phi}{|\nabla\phi|} = \frac{|\nabla\phi|^{2}\Delta\phi - \nabla\phi\cdot\bm{H}\nabla\phi}{|\nabla\phi|^{2}} ,
	\label{eq_full_curvature}
\end{equation}
where $\bm{H}$ is the Hessian of $\phi$. This gives the correct normal velocity of every level set of $\phi$, whether or not $\phi$ is an SDF. The Laplacian form evaluates $\Delta\phi$ only. It is cheaper and linear in $\phi$, but between reinitializations $\phi$ departs from an SDF and the Laplacian then no longer equals the curvature term. The full form is used by default and the consequences of the choice are illustrated in Section~\ref{sect_ex_circle}.

The stored energy term in eq.~\eqref{eq_evolution} is a Hamilton--Jacobi term and is discretized with Godunov upwinding \cite{osher2003level}. The advection term $\bm{u}\cdot\nabla\phi$ is discretized along each axis with one-sided differences on the upwind side of the local velocity component. First-order upwind differences, second-order essentially non-oscillatory (ENO) differences \cite{osher1991high} and fifth-order weighted ENO (WENO) differences \cite{jiang2000weighted} are available. For the WENO scheme, either the nonlinear weights of Jiang and Peng \cite{jiang2000weighted} or those of Borges et al. \cite{borges2008improved} can be used. The weights of Borges et al., used by default, lean less on the smoothest stencil near kinks of $\phi$ and are less dissipative, as demonstrated in Section~\ref{sect_ex_zalesak}.

Time integration is performed by explicit strong stability preserving Runge--Kutta schemes of first, second or third order \cite{gottlieb2001strong}. The time step $\Delta t$ is by default set from the combined stability condition
\begin{equation}
	\Delta t \left( \sum_{k} \frac{\max|u_{k}|}{h_{k}} + \sum_{k} \frac{2\mu\gamma}{h_{k}^{2}} + \frac{\max|v_{E}|}{\min_{k} h_{k}} \right) \le C
	\label{eq_dt}
\end{equation}
where $h_{k}$ is the grid spacing along axis $k$, $v_{E} = \mu(E_{b} - E_{a})$ is the stored energy part of the normal velocity and $C$ is a safety factor, by default 0.5 \cite{osher2003level}. For grain growth, the parabolic part of eq.~\eqref{eq_dt} dominates, which makes the explicit schemes expensive on fine grids. Semi-implicit alternatives are discussed in Section~\ref{sect_conclusions}.

The gradient form of Section~\ref{sect_properties} adds the term $-\mu\nabla\gamma\cdot\nabla\phi_{i}$ to eq.~\eqref{eq_evolution}. It acts as an advection with the velocity $\mu\nabla\gamma$, is evaluated with central differences and is not included in eq.~\eqref{eq_dt}. Since $\gamma$ is extended from the interfaces and varies over several grid spacings, the term is small compared with the curvature term. In the runs with this form in Section~\ref{sect_ex_tj}, the time step of eq.~\eqref{eq_dt} gave Courant numbers $\Delta t\sum_{k}\max|\mu\,\partial\gamma/\partial x_{k}|/h_{k}$ of at most 0.08, and halving the time step, with the same time between reinitializations, changed the junction speed by less than 0.2\% of the exact speed. These runs therefore used the time step of eq.~\eqref{eq_dt} unchanged.

\subsection{Reinitialization}\label{sect_reinit}
The evolution in eq.~\eqref{eq_evolution} and the interaction corrections in Section~\ref{sect_correction} do not preserve the signed distance property of the level set functions. The functions are therefore reinitialized at regular intervals, within a band around the interfaces outside which the values are clamped. Four methods are provided in pyLSET. The default method solves the reinitialization equation of Sussman, Smereka and Osher \cite{Sussman1994} in pseudo-time, with the subcell fix of Russo and Smereka \cite{Russo2000} in its second-order version \cite{duchene2008second}. As alternatives, the fast sweeping method (FSM) \cite{Zhao2004b}, the fast marching method (FMM) \cite{sethian1996fast} of the Python \texttt{scikit-fmm} package and a direct evaluation of the distance to the extracted interface can be used. In FSM, the grid points on each hyperplane on which the sum of the three grid indices is constant are independent and are updated together \cite{Detrixhe2013}, which vectorizes on both CPUs and GPUs.

Every reinitialization moves the interface slightly. An explicit time step, on the other hand, moves the interface by only about $\Delta t\,\mu\gamma\kappa \approx 0.1\,h^{2}\kappa$. If the level set functions are reinitialized after every time step, even a small shift per reinitialization therefore changes the effective mobility. With the second-order method, the zero contour of a circle with a radius of 16 grid spacings moves by about $10^{-4}h$ per reinitialization. In practice, reinitialization every 10 to 20 time steps is a suitable choice, as illustrated in Section~\ref{sect_ex_circle}.

\subsection{Coloring and recoloring}\label{sect_coloring}
Storing one dense level set field per region is not feasible for large polycrystals. One field in single precision on a $512^{3}$ grid occupies 0.5~GB, and 30\,000 such fields would require about 15~TB. Regions that are not neighbors can, however, share one field, an idea used for order parameters in phase field models \cite{Krill2002} and for global level set functions in finite element level set models \cite{Scholtes2015Advances}. In pyLSET, regions are assigned to fields by greedy coloring of the adjacency graph, in order of decreasing degree, such that two regions share a field only if their distance in the graph exceeds a given separation. Paths through immobile regions are not counted, since all regions along an immobile surface would otherwise be within two steps of each other, but regions facing each other across a thin immobile region are treated as neighbors. As grains disappear during an evolution, two regions in the same field may come close to each other and would merge if they came into contact. The method \texttt{do\_recoloring()} detects such pairs and moves the smaller region of each pair to a field where it has no conflicts or to a new field \cite{Krill2002,Scholtes2015Advances}. A persistent identity is kept for each region, which allows properties such as orientation, mobility and stored energy to be attached to individual grains regardless of which field holds them. In the 3D example in Section~\ref{sect_ex_3d}, about 32\,000 grains are held by 41 fields.

\subsection{Property update}\label{sect_property_update}
Interface properties given as functions, as well as the stored energy differences in eq.~\eqref{eq_evolution}, are evaluated at the grid points near the interfaces, using the neighbor identification described in Section~\ref{sect_properties}. The values are then extended to the whole grid by the closest point extension of Malladi, Sethian and Vemuri \cite{malladi1995shape}, which keeps a value nearly constant along the interface normals \cite{sethian1999level}, followed by a few passes of neighbor averaging. On a GPU, the closest interface points are found on the device by jump flooding \cite{RongTan2006}. Compared with the exact Euclidean distance transform (EDT), the chosen point is farther away than the closest one at no more than 0.2\% of the grid points, and then by at most 0.3 grid spacings. A property function that does not depend on the interface normal is evaluated once for each pair of regions rather than at every grid point, which matters for functions of the misorientation.

\subsection{Immobile regions}\label{sect_immobile}
Each region carries a flag stating whether its level set function is evolved or immobile. Immobile regions can represent, for example, free surfaces, rigid particles or inclusions. Their level set functions are not changed by the time integration or by reinitialization, and the interaction corrections treat them as fixed. Two contact conditions are available where interfaces between mobile regions meet immobile ones. The Neumann condition extends the mobile level set functions into the immobile regions, constant along the normal of the immobile surface, which makes the interfaces meet immobile surfaces at $90^{\circ}$. In a test with a GB initially inclined at $59^{\circ}$ to an immobile substrate, the contact angle evolved to $89^{\circ}$ with this condition and to $79^{\circ}$ without it. The pinned condition is a Dirichlet condition that holds the mobile level set functions fixed inside the immobile regions, so that the lines where interfaces meet immobile surfaces do not move.

\subsection{Scalar fields}\label{sect_field}
GB migration is thermally activated, and recrystallization and grain growth often take place in non-uniform or transient temperature fields. An example is local laser annealing, where a 2D level set model was used to follow the recrystallization in the strong and transient thermal gradient caused by the laser \cite{Hallberg2017}. pyLSET can therefore solve for scalar fields $u$, such as a temperature or a concentration, on the grid of the level set functions. Each field follows
\begin{equation}
	c\,\frac{\partial u}{\partial t} = \nabla\cdot\left(k\nabla u\right) + Q ,
	\label{eq_field}
\end{equation}
where $c$ is the capacity, $k$ the conductivity and $Q$ a volumetric source, each a constant, a field of local values or a function of $u$. Eq.~\eqref{eq_field} is discretized by finite volumes, with a Dirichlet, Neumann, Robin or radiation condition on each face of the domain. The time integration is implicit by default, by the backward Euler or the Crank--Nicolson scheme \cite{CrankNicolson1947}, and an explicit scheme and a steady state solution are also available. The symmetric linear system is solved by the conjugate gradient method \cite{HestenesStiefel1952} without forming the matrix, with a geometric multigrid V-cycle \cite{Trottenberg2001} as preconditioner. When $c$ or $k$ depends on $u$, its value is evaluated from $u$ at the start of the step. Radiation boundary conditions are treated by Newton iteration, with each linearized system solved by conjugate gradients.

On a $256^{3}$ grid on a GPU, an implicit step with $k\Delta t/(ch^{2}) = 1000$ then required 14 iterations, against 922 with the diagonal of the matrix as preconditioner. The interface mobility and energy of Section~\ref{sect_properties} can be multiplied by functions of the field, for example the mobility by an Arrhenius factor, or take the value of the field at the interface as an additional argument. Localized sources, at rest or moving along a path such as that of a laser or electron beam, can be added, and immobile regions can either take part in the field problem with their own properties or carry a condition on their surface. The verification of the field solver is part of the documentation of pyLSET.

\section{Data pre-processing}\label{sect_pre}
Methods for setting up level set models are held in the class \texttt{pylset\_pre}. The central method, \texttt{do\_sdf()}, generates SDFs from a pixel (2D) or voxel (3D) label array, where each distinct label defines one region. The label array can be generated by pyLSET, for example as a periodic Voronoi tessellation by \texttt{do\_voronoi\_labels()}, or be taken from experiments, such as a grain map from diffraction contrast tomography. Four methods are provided for the distance construction. The default is the exact EDT \cite{Maurer2003} of SciPy, which is linear in the number of voxels and exact with respect to the voxel centers. The FMM, the FSM and a direct ``brute force'' evaluation of the distance to the boundary extracted by marching squares are available as alternatives, the latter in 2D only. All methods follow one voxel convention, with values at the voxel centers and boundaries on the faces between voxels with different labels, so that the half-voxel offsets of the different distance libraries are accounted for. When coloring is used, \texttt{do\_sdf()} also assigns the regions to fields as described in Section~\ref{sect_coloring}. Regions to be treated as immobile are identified by their labels. Accurate construction of SDFs from experimental data, where the interfaces are only known to within a voxel, is discussed in \cite{jaiswal2026hierarchical}.

For regions defined by surfaces, \texttt{load\_surface()} reads 2D line segments or 3D triangles from STL, VTK and Gmsh files. CAD files in STEP, IGES or BREP formats are first meshed by Gmsh \cite{Geuzaine2009}. The method \texttt{do\_surface\_sdf()} computes the exact distance within the interface band and assigns the sign from crossings along grid lines, which assumes a closed surface. It reports odd crossing counts and disagreements between axes. Small openings may be bridged, while the inside of a surface with a large opening is undefined. Nested closed surfaces define the region between them. Surface-derived or analytic SDFs can replace label-based distances, especially for immobile regions with scalar-field boundary conditions.

\section{Tools for data transfer}\label{sect_io}
Since pyLSET is written in Python, the whole Python ecosystem is available for pre- and post-processing of pyLSET simulation data. Dedicated methods for data transfer are held in the class \texttt{pylset\_io}. Grid data, such as the region identities and the maximum over all level set fields, is written as compressed VTK image data, which stores only the origin, spacing and dimensions of the grid and is the most compact VTK format for uniform Cartesian grids. The interfaces are written as polylines (2D) or triangulated surfaces (3D) in VTK polydata format, with the field index and region identity of each element, and time series are grouped in collection files. These files are conveniently handled in software such as ParaView. For visualization of selected regions, \texttt{mesh\_domain()} meshes the interior of one, several or all regions with triangles in 2D or tetrahedra in 3D, each carrying the identity of its region. The boundary of each region is extracted as the zero contour of its level set function by marching squares or cubes \cite{lorensen1987marching}, and the interior is meshed by Gmsh \cite{Geuzaine2009}, with elements that grow in size away from the boundary. Regions are meshed independently and in parallel processes. The meshes are written as VTK unstructured grids, where sets of regions can be selected by their identity, as in Fig.~\ref{fig_flagship_3d}. In addition, the complete simulation state, comprising the configuration, the grid, the region bookkeeping and the level set fields, can be saved to and loaded from a pyLSET-specific HDF5 format. This is useful for post-processing and for restarting long simulations, for example when running on remote hardware such as clusters.

\section{Examples}\label{sect_examples}
The examples in this section are run in dimensionless units, with unit grid spacing unless otherwise stated, and times are given as dimensionless time $t$. The examples are provided as Jupyter notebooks or Python scripts together with the pyLSET package. The computations were made on a desktop workstation with an Intel Xeon W-2245 CPU and an NVIDIA Quadro RTX 8000 GPU with 48~GB of memory.

\subsection{Example 1: curvature-driven shrinkage of a circle and a sphere}\label{sect_ex_circle}
\begin{figure}[tp!]
	\centering
	\includegraphics[width=\textwidth]{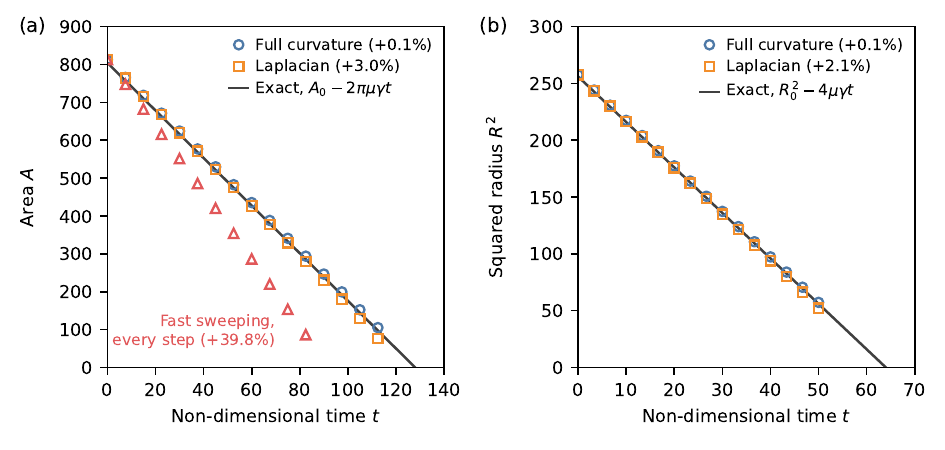}
	\caption{Curvature-driven shrinkage of (a) a circle on a $64^2$ grid and (b) a sphere on a $64^3$ grid, both with an initial radius of 16 grid spacings, against dimensionless time $t$. The lines are the exact solutions. Unless stated otherwise, the level set function is reinitialized every 20 time steps by the second-order method. The percentages are the errors of the fitted rates relative to the exact rates. Every third (a) or second (b) computed state is plotted.}
	\label{fig_shrink}
\end{figure}

A circular region of radius $R$ that shrinks under isotropic curvature flow loses area at the constant rate $\mathrm{d}A/\mathrm{d}t = -2\pi\mu\gamma$, which makes it a basic check of the curvature term and of its interaction with reinitialization. For a circle with an initial radius of 16 grid spacings on a $64^{2}$ grid and reinitialization every 20 time steps, the computed area rate is $0.1\%$ above the exact value with the full curvature form in eq.~\eqref{eq_full_curvature} and $3.0\%$ above it with the Laplacian form, since $\phi$ departs from an SDF between reinitializations (Fig.~\ref{fig_shrink}(a)). The rates are fitted to the area until it has dropped to $20\%$ of its initial value. If the level set function is instead reinitialized after every time step, the errors grow to $2.1\%$ and $4.0\%$, respectively, for the reason given in Section~\ref{sect_reinit}. With the first-order FSM in place of the second-order reinitialization, the area rate is $5.1\%$ too high with reinitialization every 20 time steps and $40\%$ too high with reinitialization after every time step, which shows the importance of an accurate reinitialization. In 3D, a shrinking sphere follows $R^{2} = R_{0}^{2} - 4\mu\gamma t$. For $R_{0} = 16$ on a $64^{3}$ grid with reinitialization every 20 time steps, and $R$ taken from the enclosed volume, the computed rate of $R^{2}$ is $0.1\%$ above the exact value with the full curvature form and $2.1\%$ above it with the Laplacian form (Fig.~\ref{fig_shrink}(b)). Grain growth in 2D polycrystals with coloring and recoloring is shown in Example~6, in Section~\ref{sect_ex_geometry}.

\subsection{Example 2: a traveling triple junction with unequal interface energies}\label{sect_ex_tj}
This example follows the triple junction test in \cite{Hallberg2019}. Grain 1 fills the upper part of the domain and grains 2 and 3 the lower part, separated by a vertical boundary with energy $\gamma_{v}$. The two curved boundaries have the energy $\beta\gamma_{v}$. With mirror boundaries at the walls, the configuration evolves into a traveling wave with the analytical solution given in \cite{Garcke1999}. The dihedral angle at the junction is $\chi = 2\arccos\left(1/(2\beta)\right)$ and the junction moves with the speed $v = \mu \beta\gamma_v(\pi - \chi)/L$, where $L$ is the width of the domain. The domain is $L$ wide and $1.25L$ high, with the junction initially at three quarters of the height, and the grid spacing is $h = 1$ for both $L = 64$ and $L = 128$. Since curvature flow has no intrinsic length scale, and the band width and the interval between reinitializations are given in grid spacings and time steps, the domain with $L = 128$ is equivalent to the domain with $L = 64$ on a grid with $h = 1/2$, with the time scaled by a factor of four. The width $L = 128$ thus corresponds to a refinement of the grid by a factor of two. The energy is given as a function of the grains on either side of each boundary, and the source term correction with junction weights from Section~\ref{sect_correction} is used.

\begin{figure}[tbp!]
	\centering
	\includegraphics[width=\textwidth]{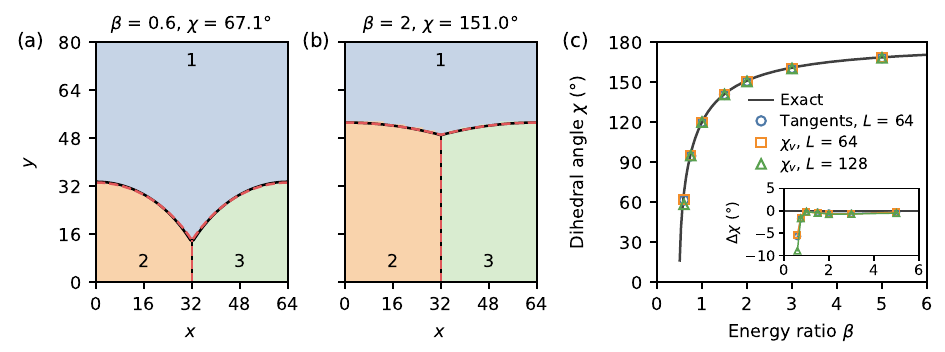}
	\caption{The traveling triple junction of Example~2 on a grid of width $L = 64$, with reinitialization and property update every 20 time steps. (a) and (b) The boundaries at $t = 1024$ for $\beta = 0.6$ and $\beta = 2$ (solid) and the traveling wave solution of \cite{Garcke1999} (dashed), placed at the computed junction position. (c) The dihedral angles of Table~\ref{tab_tj} against $\beta$, with the deviation $\Delta\chi = \chi - \chi_{\mathrm{exact}}$ from the exact angle in the inset.}
	\label{fig_tj}
\end{figure}

Table~\ref{tab_tj} compares the computed angles with the exact ones. Fig.~\ref{fig_tj} shows the boundaries for $\beta = 0.6$ and $\beta = 2$ in the traveling wave regime, which follow the analytical profiles except within about one grid spacing of the junction, and the angles of Table~\ref{tab_tj} against $\beta$. The angle is evaluated in two ways, from the boundary tangents extrapolated to the junction and from the measured junction speed, $\chi_{v} = \pi - vL/(\mu \beta\gamma_{v})$. For $\beta \ge 0.75$, the deviations are within $2^{\circ}$. The deviations grow as the wetting limit $\beta \to 1/2$ is approached and do not decrease with grid refinement, from $L = 64$ to $L = 128$ grid spacings across the domain. Without junction weights, the heterogeneous form gives angles of about $120^{\circ}$ for all $\beta$, with either the projection or the source term correction, and junction speeds that are wrong by the corresponding factor. This is in line with the observations in \cite{Murgas2021}. The gradient form moves the angles in the right direction, but it overshoots for larger $\beta$ and stops the junction for $\beta = 5$. Within one or two grid spacings of a junction the level sets do not form a sharp corner, and angles measured on a small circle around the junction point are biased by an amount that decreases with the radius of the circle, cf. \cite{Murgas2021}. This is why the tangents are extrapolated to the junction in Table~\ref{tab_tj}.

The junction speed depends on the interval between reinitializations, while property-update intervals have little effect. For $\beta = 1$, the speed stayed within 1.5\% of the exact value for intervals of 2 to 80 time steps. For $\beta = 2$, it was 7.5\% and 12\% too high at intervals of 2 and 80 steps, respectively, and 1\% and 2\% too high at 10 and 20 steps. Each reinitialization shifts the contours by up to a quarter grid spacing within two spacings of the junction, which takes 10 to 20 steps to recover. Over 80 steps, the gradient norms fall to 0.87 in the upper grain and 0.80 in the lower grains for $\beta = 2$. Because the source term changes level set values, these unequal norms alter contour displacement and increase the speed to 1.8 times the exact value near the end of the interval. For $\beta = 1$, the norms decrease equally and the speed does not drift. Multiplying the source term by the local gradient norm removes this drift. For $\beta = 2$, the error then falls from 12\% at 2 steps to 3\% at 20 steps and 0.6\% at 80 steps. Table~\ref{tab_tj} uses 20-step intervals. Between 10 and 20 steps, $\chi_v$ changes by less than $0.5^{\circ}$.

\begin{figure}[tp!]
	\centering
	\includegraphics[width=\textwidth]{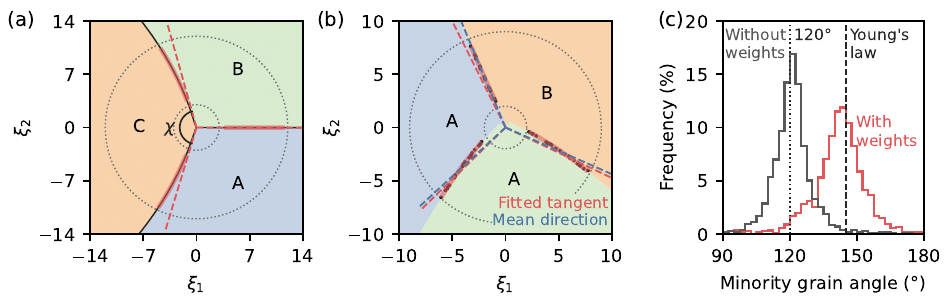}
	\caption{Junction angles with unequal interface energies in 3D. (a) Slice through the axis of the lens-shaped grain C on a $256^{3}$ grid near the rim, with the coordinates $\xi_{1}$ and $\xi_{2}$ in grid spacings from the junction. The dotted circles bound the fit window, and the thick and dashed red lines are the fitted parabolas and their tangents at the junction, which give $\chi = 147.5^{\circ}$ in this slice. (b) Cut normal to a triple line in the polycrystal, with the boundary points within one grid spacing of the cut (dots), the fitted tangents, which give $142.0^{\circ}$ in the minority grain B, and the mean directions of the points, which give $136.3^{\circ}$. (c) Distributions of the minority grain angle at $t = 40$ with and without junction weights, with $120^{\circ}$ (dotted) and Young's law (dashed).}
	\label{fig_junctions}
\end{figure}

The junction weights were also tested on curved triple lines in 3D. A lens-shaped grain C between grains A and B, with $\gamma_{AB} = 0.52$ and $\gamma_{AC} = \gamma_{BC} = 1$, has the angle $\chi = 2\arccos(\gamma_{AB}/2) = 149.9^{\circ}$ inside the lens at its rim. Measured from parabolas fitted to the boundaries in planes through the lens axis and extrapolated to the rim, Fig.~\ref{fig_junctions}(a), the angle was between $148.1^{\circ}$ and $148.4^{\circ}$ on a $256^{3}$ grid while the lens shrank to less than half of its volume. The same measurement gave $118.5^{\circ}$ for equal energies, so part of the deviation stems from the measurement. In a polycrystal of 300 grains on a $96^{3}$ grid, the grains were assigned at random to two types, with the energy 0.6 for boundaries within a type and 1 for boundaries between types. Young's law then gives $145.1^{\circ}$ in the minority grain, that is in the single grain of one type at triple lines where it meets two grains of the other type. The angles were measured in the same way in the plane normal to each triple line, Fig.~\ref{fig_junctions}(b). With junction weights, the median minority grain angle was $142.6^{\circ}$, Fig.~\ref{fig_junctions}(c), while it was $120.8^{\circ}$ without them, and with equal energies all medians were within $0.5^{\circ}$ of $120^{\circ}$. Directions taken from the mean position of the boundary points, without a fit, gave angles about $6^{\circ}$ lower, which shows that junction angles in polycrystals need the same care in their measurement as in Table~\ref{tab_tj}.

\begin{table}[tp!]
	\centering
	\caption{Dihedral angles $\chi$ (degrees) of the traveling triple junction in Example~2, for the energy ratio $\beta$ between the curved and the vertical boundaries and for the domain widths $L = 64$ and $L = 128$ with the grid spacing $h = 1$. The width $L = 128$ is equivalent to the domain of width $L = 64$ on a grid refined by a factor of two. The angles are evaluated from the boundary tangents extrapolated to the junction and from the junction speed ($\chi_{v}$).}
	\label{tab_tj}
	\begin{tabular}{ccccc}
		\hline
		$\beta$ & Exact $\chi$ & Tangents, $L = 64$ & $\chi_v$, $L = 64$ & $\chi_{v}$, $L = 128$ \\
		\hline
		0.6  & 67.1  & 61.4  & 61.7  & 58.2  \\
		0.75 & 96.4  & 94.6  & 94.8  & 94.7  \\
		1    & 120.0 & 119.8 & 119.7 & 119.8 \\
		1.5  & 141.1 & 140.7 & 140.6 & 140.6 \\
		2    & 151.0 & 150.5 & 150.4 & 150.3 \\
		3    & 160.8 & 160.2 & 160.1 & 160.1 \\
		5    & 168.5 & 168.2 & 168.2 & 168.0 \\
		\hline
	\end{tabular}
\end{table}

\subsection{Example 3: static recrystallization in 2D}\label{sect_ex_rx}
The stored energy term was verified against two exact solutions. A flat boundary between regions with a stored energy difference $\Delta E$ moves at the speed $\mu\Delta E$, which was reproduced to within 0.1\% with both the projection and the source term corrections. A circle of radius $R$ with a lower stored energy than its surroundings follows $\mathrm{d}R/\mathrm{d}t = \mu(\Delta E - \gamma/R)$. It grows above the critical radius $\gamma/\Delta E$ and shrinks below it, and the computed radius followed the exact solution to within 0.25 grid spacings.

New regions, such as nuclei of recrystallized grains, are introduced by \texttt{add\_domain()}. It takes the coordinates of the centers and a radius and adds discs in 2D or spheres in 3D. Each new region gets the exact signed distance to its disc or sphere and is cut out of the mobile regions it overlaps. With coloring, it is placed in an existing field that has no region close to it, so that the number of fields grows only when needed. The function can be called at any time during a simulation, which allows nucleation at a given rate. A nucleus added in this way to a matrix with a higher stored energy follows the radius equation above with the same accuracy as a circle constructed by \texttt{do\_sdf()}.

Static recrystallization is simulated in a periodic square of $512^2$ grid points with a deformed polycrystal of 200 grains, generated as a Voronoi tessellation with a mean equivalent diameter of 41 grid spacings. All deformed grains have the stored energy $E = 0.5$, the recrystallized grains have no stored energy, and the interface mobility and energy are 1 for all interfaces. The nuclei have the radius $R_{0} = 5$, above the critical radius $\gamma/E = 2$. Two nucleation conditions are compared. In the first, 60 nuclei are placed at random positions at $t = 0$ (site saturation). In the second, nucleation is attempted at random positions with the constant rate $\dot{N} = 2.4\cdot10^{-6}$ per unit area and time, and after each cycle of 20 time steps the new nuclei are added where they lie entirely in deformed material. The recrystallized fraction $X$ is compared with the theory of Kolmogorov, Johnson, Mehl and Avrami (KJMA) \cite{Kolmogorov1937,Johnson1939,Avrami1939}, $X = 1 - \exp(-X_{\mathrm{ext}})$, where the extended fraction $X_{\mathrm{ext}}$ is the area fraction that the nuclei would cover if they grew without impingement. Here, $X_{\mathrm{ext}}$ is computed with the exact growth law of an isolated nucleus, $\mathrm{d}R/\mathrm{d}t = \mu(E - \gamma/R)$ with $R(0) = R_{0}$. For the constant nucleation rate, each accepted nucleus was weighted by $1/[1-X(t_{i})]$, where $t_{i}$ is its time of formation, to account for nucleation per untransformed area as assumed by KJMA.

\begin{figure}[tp!]
	\centering
	\includegraphics[width=\textwidth]{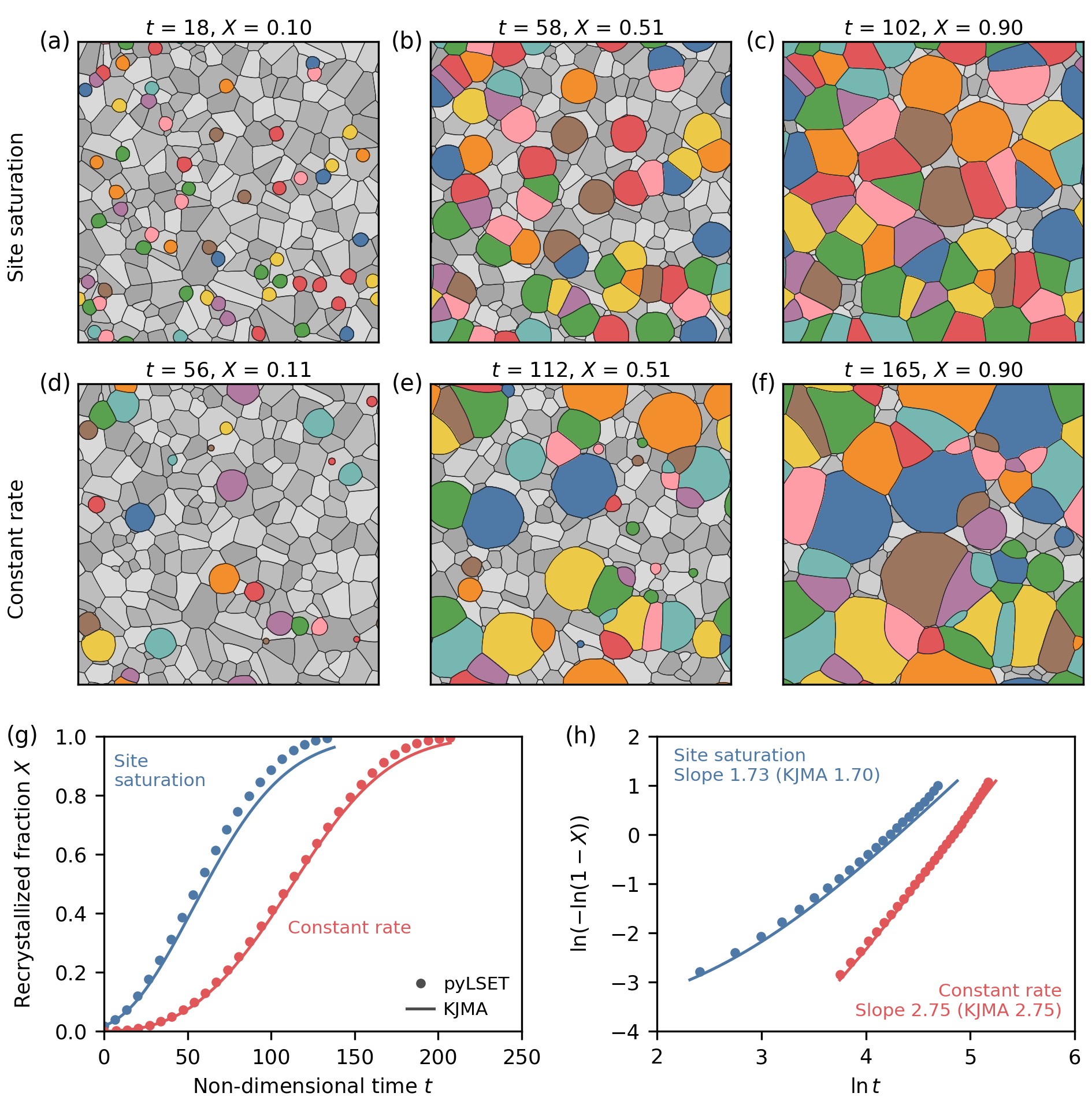}
	\caption{Static recrystallization of a deformed polycrystal on a $512^{2}$ grid, with (a) to (c) site saturation and (d) to (f) a constant nucleation rate. The snapshots show the microstructure at recrystallized fractions of about 0.1, 0.5 and 0.9, with deformed grains in gray and recrystallized grains in color. (g) The recrystallized fraction $X$ against dimensionless time $t$ and (h) the Avrami plot, with the simulations as markers and KJMA, using the exact growth law of an isolated nucleus, as lines. The slopes are fitted for $0.05 < X < 0.95$.}
	\label{fig_recrystallization}
\end{figure}

Fig.~\ref{fig_recrystallization} shows the microstructures and the kinetics. With site saturation, recrystallization is complete ($X = 0.996$) at $t = 138$ after 1240 time steps and 81 seconds of wall time. With the constant nucleation rate, it is complete at $t = 207$ after 1860 time steps and 119 seconds, with 47 nuclei formed out of 109 attempts. No voids appear, and the number of fields grows from 13 to 18 and 21, respectively. In both cases the kinetics follow KJMA closely. The Avrami exponents fitted for $0.05 < X < 0.95$ are 1.73 and 2.75, against 1.70 and 2.75 for the KJMA curves. These are below the values 2 and 3 for a constant growth rate, since the nuclei start at a finite radius and grow slowly at first because of their curvature. The simulations recrystallize slightly faster than KJMA predicts. They reach $X = 0.5$ at $t = 56.5$ instead of 61.2 with site saturation and at $t = 111.0$ instead of 113.1 with the constant nucleation rate. A single nucleus grows at the exact rate in a uniform matrix, but about 4\% faster in the deformed polycrystal, since the triple junctions where its boundary crosses the boundaries of the deformed grains pull it forward. Small pockets of deformed material left between recrystallized grains are also consumed faster than KJMA assumes, since the interface tension adds to the stored energy driving force there. Both effects come from the interface energy, which KJMA with the growth law of an isolated nucleus does not account for.

\subsection{Example 4: advection of Zalesak's disc}\label{sect_ex_zalesak}
Advection by a prescribed velocity field is tested by the slotted disc of Zalesak \cite{zalesak1979fully}, which is rotated through one full revolution as a rigid body. The disc has the radius 15 and the center $(50,75)$ in a $100\times100$ domain, and the slot is 5 wide and reaches 25 from the bottom of the disc. Results are reported as the area change and as the shape error $\eta_{\mathrm{shape}} = P_{\mathrm{exact}}^{-1}\int|H(\phi_{\mathrm{exact}}) - H(\phi)|\,\mathrm{d}A$, where $P_{\mathrm{exact}}$ is the perimeter of the exact interface \cite{enright2002hybrid}. Here, $H$ is the sharp Heaviside function, equal to 1 for a positive argument and 0 otherwise, as distinct from the smoothed function in eq.~\eqref{eq_source}. The integral is evaluated at $10\times10$ points in each grid cell, where $\phi$ is interpolated bilinearly.

\begin{figure}[tp!]
	\centering
	\includegraphics[width=\textwidth]{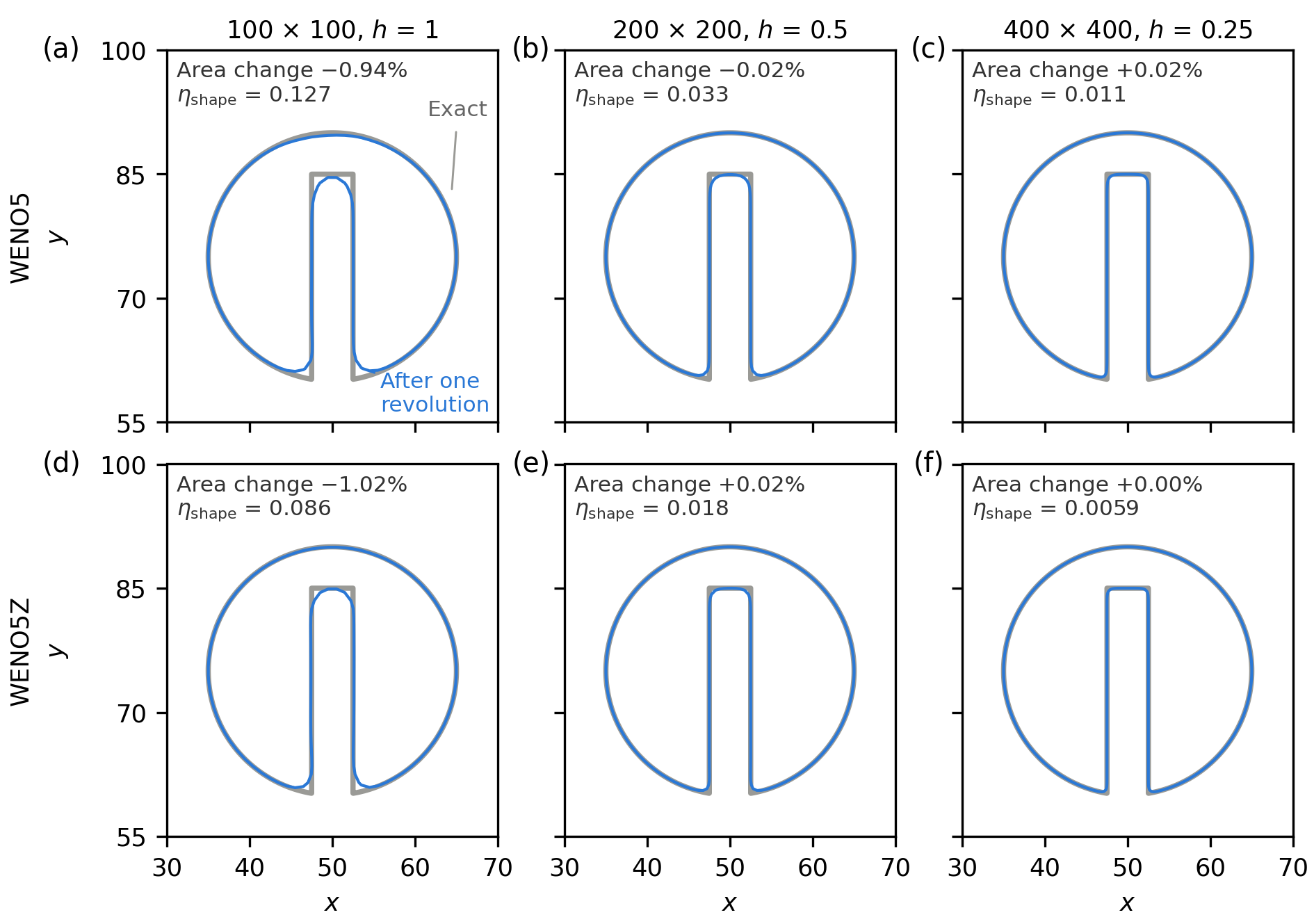}
	\caption{Zalesak's disc after one revolution (blue), compared with the exact shape (gray), on grids with $100^{2}$, $200^{2}$ and $400^{2}$ points. (a) to (c) With the WENO weights of Jiang and Peng \cite{jiang2000weighted} (WENO5) and (d) to (f) with the weights of Borges et al. \cite{borges2008improved} (WENO5Z). No reinitialization is used, and the time integration is the third-order Runge--Kutta scheme with a Courant number of 0.5. The area change and the shape error $\eta_{\mathrm{shape}}$ are given in each panel.}
	\label{fig_zalesak}
\end{figure}

Fig.~\ref{fig_zalesak} shows the disc after one revolution on three grids, with the two sets of WENO weights and without reinitialization. On the $100^{2}$ grid, the shape error is 0.127 with the weights of Jiang and Peng and 0.086 with those of Borges et al., to be compared with 0.61 reported in \cite{enright2002hybrid} for the former weights with reinitialization after every time step. The shape error falls by about a factor of three for each halving of the grid spacing, to 0.011 and 0.0059 on the $400^{2}$ grid, and the area change is a few hundredths of a percent from the $200^{2}$ grid on. The weights of Borges et al. lower the shape error by between a third and a half on all grids, while the cost of the advection term is 8--13\% higher without compilation and at most 8\% higher with it. Each reinitialization rounds sharp corners slightly. In a rigid motion, where the level set function remains an SDF, reinitialization is therefore best left out or done rarely. Corresponding results for the single vortex test and for the 3D deformation test \cite{enright2002hybrid} are given in the pyLSET documentation.

\subsection{Example 5: grain growth in a 3D polycrystal}\label{sect_ex_3d}
\begin{figure}[tp!]
	\centering
	\includegraphics[width=0.9\textwidth]{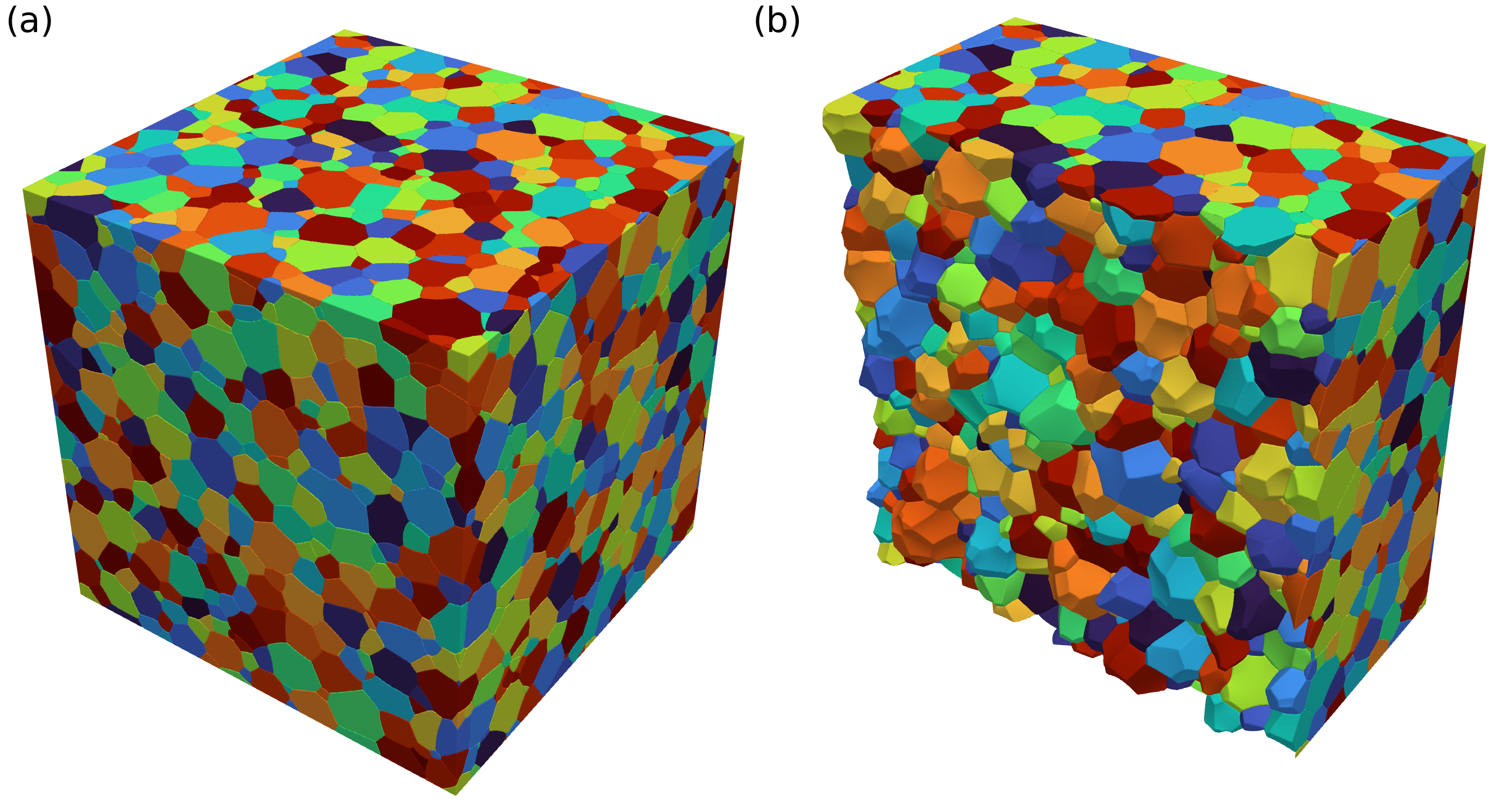}
	\caption{The 3D polycrystal at $t = 667$, with 3202 of the initial 32\,042 grains remaining on the $512^{3}$ grid. (a) All grains. (b) The grains whose centroids lie in one half of the domain, showing the grain shapes inside the polycrystal. The grain interiors are meshed by \texttt{mesh\_domain()} and rendered in ParaView, with grains colored at random.}
	\label{fig_flagship_3d}
\end{figure}

To demonstrate pyLSET on a problem of realistic size, isotropic grain growth is simulated in a periodic 3D polycrystal on a $512^{3}$ grid. The initial microstructure is a Voronoi tessellation with 32\,042 grains and a mean equivalent grain diameter of 20 grid spacings, held by 41 colored fields in single precision. Every 20 time steps, the regions are recolored and the fields are reinitialized, corrected by the projection in eq.~\eqref{eq_mbo} and reinitialized again. The simulation is run until 10\% of the grains remain.
The run took 8000 time steps and 15.5 hours of wall time. Recoloring increased the number of fields from 41 to 54, and the peak GPU memory was 33.2~GB, above the value in Table~\ref{tab_scaling} since the number of fields grew during the run. Fig.~\ref{fig_flagship_3d} shows the microstructure at $t = 667$, when 3202 grains remain, rendered from a tetrahedral mesh of the grain interiors made by \texttt{mesh\_domain()}, see Section~\ref{sect_io}.

\begin{figure}[tp!]
	\centering
	\includegraphics[width=\textwidth]{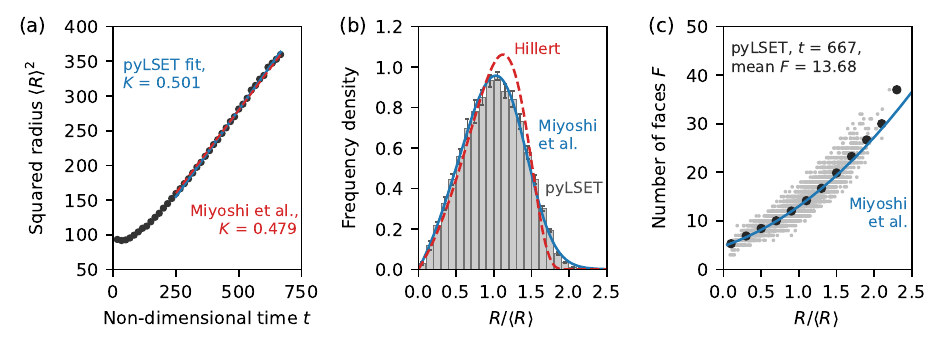}
	\caption{Statistics of the 3D grain growth simulation. (a) Square of the mean equivalent grain radius against dimensionless time $t$, with a linear fit for $t \geq 300$ and the slope $K = 0.479$ of Miyoshi et al. \cite{Miyoshi2017}. (b) Distribution of the normalized grain radius, averaged over 17 states from $t = 400$ to $t = 667$ with error bars showing the standard deviation, compared with the steady-state distribution of Miyoshi et al. and the distribution of Hillert \cite{Hillert1965}. (c) Number of faces against normalized grain radius at $t = 667$, for each grain (gray) and averaged over size classes (black), compared with eq.~(6) of Miyoshi et al.}
	\label{fig_flagship_stats}
\end{figure}

The grain size is measured by the equivalent radius $R = (3V/4\pi)^{1/3}$, where $V$ is the grain volume. Volumes were computed every 200 time steps from the domain map. Since the map was taken before the interaction correction, the volumes were scaled to fill the domain. Fig.~\ref{fig_flagship_stats}(a) shows that, after an initial transient, $\langle R\rangle^{2}$ grows linearly with time, as in the parabolic law $\langle R\rangle^{2} - \langle R_{0}\rangle^{2} = K \mu \gamma (t - t_{0})$. A fit for $t \geq 300$ gives $K = 0.501$, which is within 5\% of the value $K = 0.479$ found by Miyoshi et al. \cite{Miyoshi2017} for the steady state of phase field simulations with up to $2560^{3}$ grid points. The ratio $\rho = \langle R\rangle^{2}/\langle R^{2}\rangle$, which characterizes the width of the size distribution, settles at 0.869 when about 30\% of the initial grains remain, close to the steady-state value 0.866 of \cite{Miyoshi2017}. The distribution of $R/\langle R\rangle$, averaged over the states from $t = 400$ to $t = 667$ in Fig.~\ref{fig_flagship_stats}(b), agrees with the steady-state distribution derived by Miyoshi et al. from mean field theory (their eq.~(4) with $\rho = 0.866$ and their parameter $\gamma_{\mathrm{M}} = 3.17$, normalized in $R/\langle R\rangle$) and is broader than the distribution of Hillert \cite{Hillert1965}. In the final state, the grains have 13.68 faces on average, and the mean number of faces in each size class follows the relation between faces and size given by Miyoshi et al., Fig.~\ref{fig_flagship_stats}(c). In their simulations the steady state was reached after 98\% of the initial grains had vanished, while the distributions changed little once 10\% remained. The present run ends at 10\% of the initial grains, which gives larger statistical scatter, but the published steady state is reproduced within this scatter.


The computational performance was assessed with the same setup for grid sizes from $64^{3}$ to $576^{3}$, keeping the mean grain size fixed so that the number of grains grows with the grid volume. Table~\ref{tab_scaling} lists the number of grains, the number of fields, the peak GPU memory and the wall time per time step for single and double precision. The wall time includes the recoloring, reinitialization and correction, averaged over the time steps of a cycle. Functions were compiled with \texttt{torch.compile} and the CPU runs used four threads. On the GPU, the time per grid point and time step is nearly independent of the grid size, about 0.04~$\upmu$s in single precision and 0.23~$\upmu$s in double precision. The large difference between the two precisions is specific to GPUs with a low double precision throughput, such as the present one. In single precision, grids up to $576^{3}$ with 45\,622 grains fit in the memory of the GPU, while $448^3$ was the largest grid in double precision. Compared with the four CPU threads, the GPU was faster by a factor of 62 in single precision and 21 in double precision on the $256^{3}$ grid.

For the $512^{3}$ grid in single precision, the time steps account for 23\% of the wall time, the reinitialization and correction for 61\% and the recoloring for 16\%. Reinitialization thus dominates the cost, as also reported for finite element level set models \cite{scholtes2016phd}. The initial SDFs are constructed on the host CPU, which for the $512^{3}$ grid took 18 minutes and 48~GB of host memory, about 2\% of the wall time of the simulation.

\begin{table}[tp!]
	\centering
	\caption{Computational performance of 3D grain growth simulations with a fixed mean grain size, for single and double floating point precision. Memory is the peak GPU memory and time is the wall time per time step, including recoloring, reinitialization and correction every 20 time steps. The GPU is an NVIDIA Quadro RTX 8000 with 48~GB of memory and the CPU runs used four threads of an Intel Xeon W-2245 CPU. The numbers should only be read as indicative, since they depend strongly on the hardware.}
	\label{tab_scaling}
	\begin{tabular}{ccccccc}
		\toprule
		& & & \multicolumn{2}{c}{GPU memory [GB]} & \multicolumn{2}{c}{Time per step [s], GPU / CPU} \\
		\cmidrule(lr){4-5} \cmidrule(lr){6-7}
		Grid & Grains & Fields & single & double & single & double \\
		\midrule
		$64^3$  & 63     & 33 & 0.25  & 0.48  & 0.017 / 0.38 & 0.054 / 1.27 \\
		$128^3$ & 501    & 40 & 0.52  & 1.04  & 0.091 / 4.08 & 0.50 / 8.36 \\
		$192^3$ & 1690   & 41 & 1.42  & 2.81  & 0.29 / 17.2  & 1.70 / 30.9 \\
		$256^3$ & 4005   & 41 & 3.34  & 6.66  & 0.66 / 40.9  & 3.99 / 84.2 \\
		$320^3$ & 7823   & 40 & 6.41  & 12.8  & 1.24 / --    & 7.58 / --   \\
		$384^3$ & 13\,518 & 41 & 11.3 & 22.5  & 2.27 / --    & 13.4 / --   \\
		$448^3$ & 21\,466 & 41 & 17.9 & 35.7  & 3.76 / --    & 20.8 / --   \\
		$512^3$ & 32\,042 & 41 & 26.7 & --    & 5.71 / --    & -- \\
		$576^3$ & 45\,622 & 41 & 38.0 & --    & 8.17 / --    & -- \\
		\bottomrule
	\end{tabular}
\end{table}

\subsection{Example 6: grain growth in non-rectangular geometries}\label{sect_ex_geometry}
The computational grid of pyLSET is rectangular, but immobile regions (Section~\ref{sect_immobile}) allow interface networks to evolve in other geometries. The geometry is described by the level set function of an immobile region, which is never changed, and the mobile regions fill the rest of the grid. With the Neumann contact condition, interfaces meet the immobile surface at $90^{\circ}$, which corresponds to equal energies of the two mobile regions against the immobile phase. An immobile region can thus represent a hole, an inert particle or the outer surface of a specimen. Since the level set function of the immobile region does not evolve, it should be smooth from the start. Here it is set to the exact signed distance to a circle or a cylinder, while the mobile regions are generated as a Voronoi tessellation restricted to the mobile part of the grid. Shapes without an analytic SDF can be read from surface files, as described in Section~\ref{sect_pre}.

Three cases are considered, all with isotropic interface properties and unit mobility and energy. In the first, a periodic square of $512^{2}$ grid points holds 523 grains with a mean equivalent diameter of 25 grid spacings and an immobile disc of radius 60 at its center, representing a hole or an inert inclusion. In the second, the immobile region is the outside of a disc of radius 240 in a square of $512^{2}$ grid points, and 405 grains with a mean equivalent diameter of 24 grid spacings grow inside the disc, which is the outer boundary of the polycrystal. In the third, a wire is modeled by a cylinder of radius 40 along the periodic axis of a $96 \times 96 \times 288$ grid, with 987 grains of a mean equivalent diameter of 14 grid spacings inside the cylinder and an immobile region outside. Each case is run in double precision until 10\% of the initial grains remain, with recoloring, reinitialization and correction every 20 time steps as in Section~\ref{sect_ex_3d}.

\begin{figure}[tp!]
	\centering
	\includegraphics[width=\textwidth]{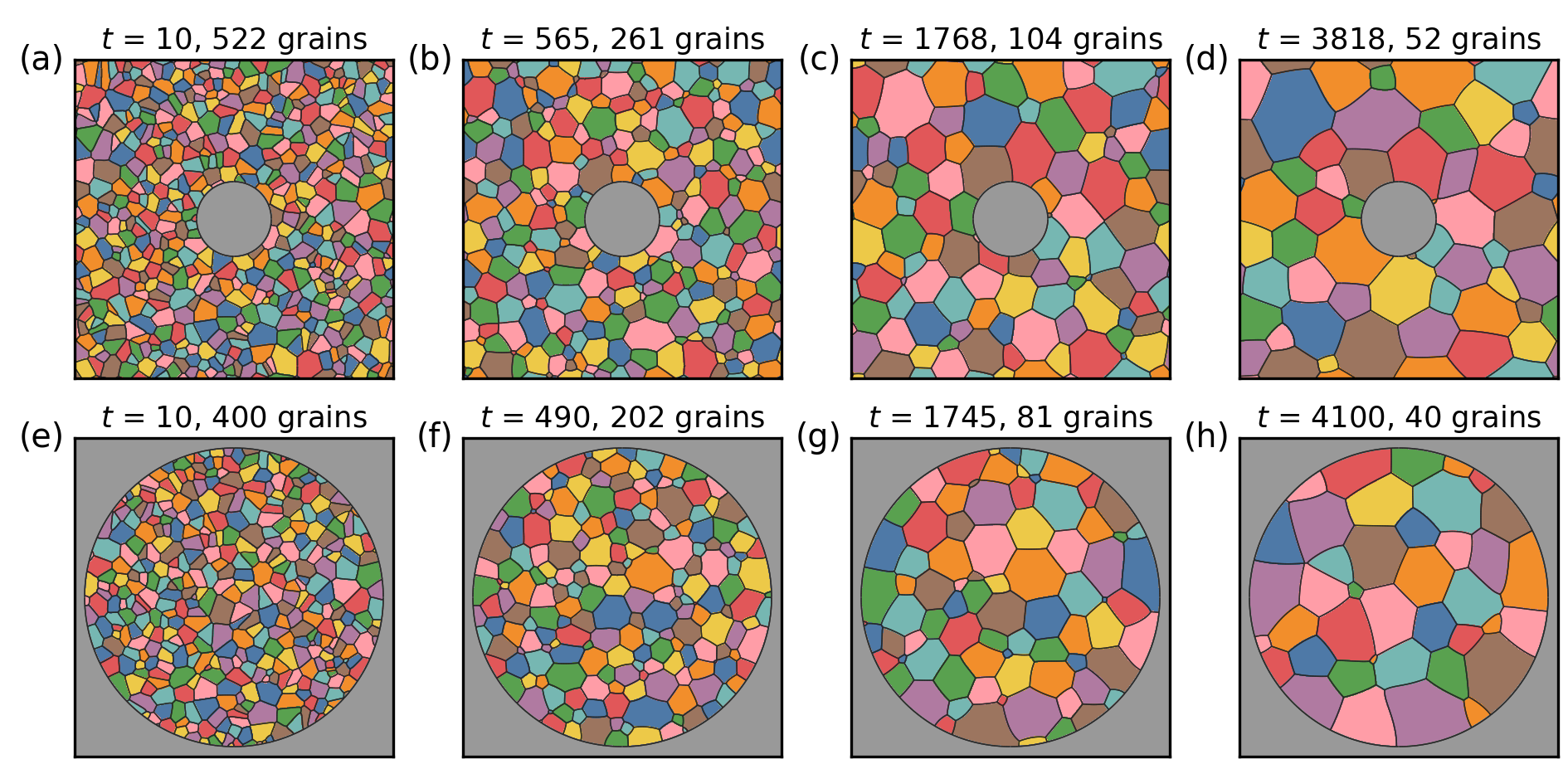}
	\caption{Grain growth (a) to (d) around an immobile hole in a periodic square and (e) to (h) inside an immobile circular boundary, both on $512^{2}$ grids. The immobile regions are gray and the grain boundaries are drawn as thin lines. The grain interiors are meshed by \texttt{mesh\_domain()} and colored so that neighboring grains differ.}
	\label{fig_geometry_2d}
\end{figure}

Fig.~\ref{fig_geometry_2d} shows the two 2D cases. The hole case ends at $t = 3818$ with 52 grains after 30\,540 time steps and 50 minutes of wall time, and the disc case ends at $t = 4100$ with 40 grains after 32\,800 time steps and 53 minutes. The zero contour of the immobile region stays a smooth circle throughout, since its level set function is never changed. After every correction, the grains fill the region outside the hole or inside the disc without voids, and the area they cover stays constant. Recoloring increased the number of fields from 14 to at most 20 in the hole case and to at most 19 in the disc case. Since paths through the immobile region are not counted by the coloring (Section~\ref{sect_coloring}), grains on opposite sides of the hole can share a field.

The GBs meet the immobile surface close to $90^{\circ}$, as set by the Neumann contact condition. The contact angle was measured on the zero contours from \texttt{mesh\_domain()}, by fitting a line to each GB between 2 and 6 grid spacings from the surface and comparing it with the normal of the circle. In the final states, the deviation from $90^{\circ}$ has a median of $1.8^{\circ}$ and a maximum of $4.4^{\circ}$ at the 34 contacts on the outer boundary of the disc case. Around the hole, the median over 18 contacts is $9.9^{\circ}$, with larger deviations where small grains vanish at the surface and the adjacent boundaries move quickly along it. A single boundary that initially meets the circle $30^{\circ}$ off the normal relaxes toward $90^{\circ}$ at a similar rate on the hole and on the disc, so the larger deviations around the hole are not caused by the convex surface. They are attributed to boundaries that have not yet relaxed after grains vanished at the small hole.

\begin{figure}[tp!]
	\centering
	\includegraphics[width=\textwidth]{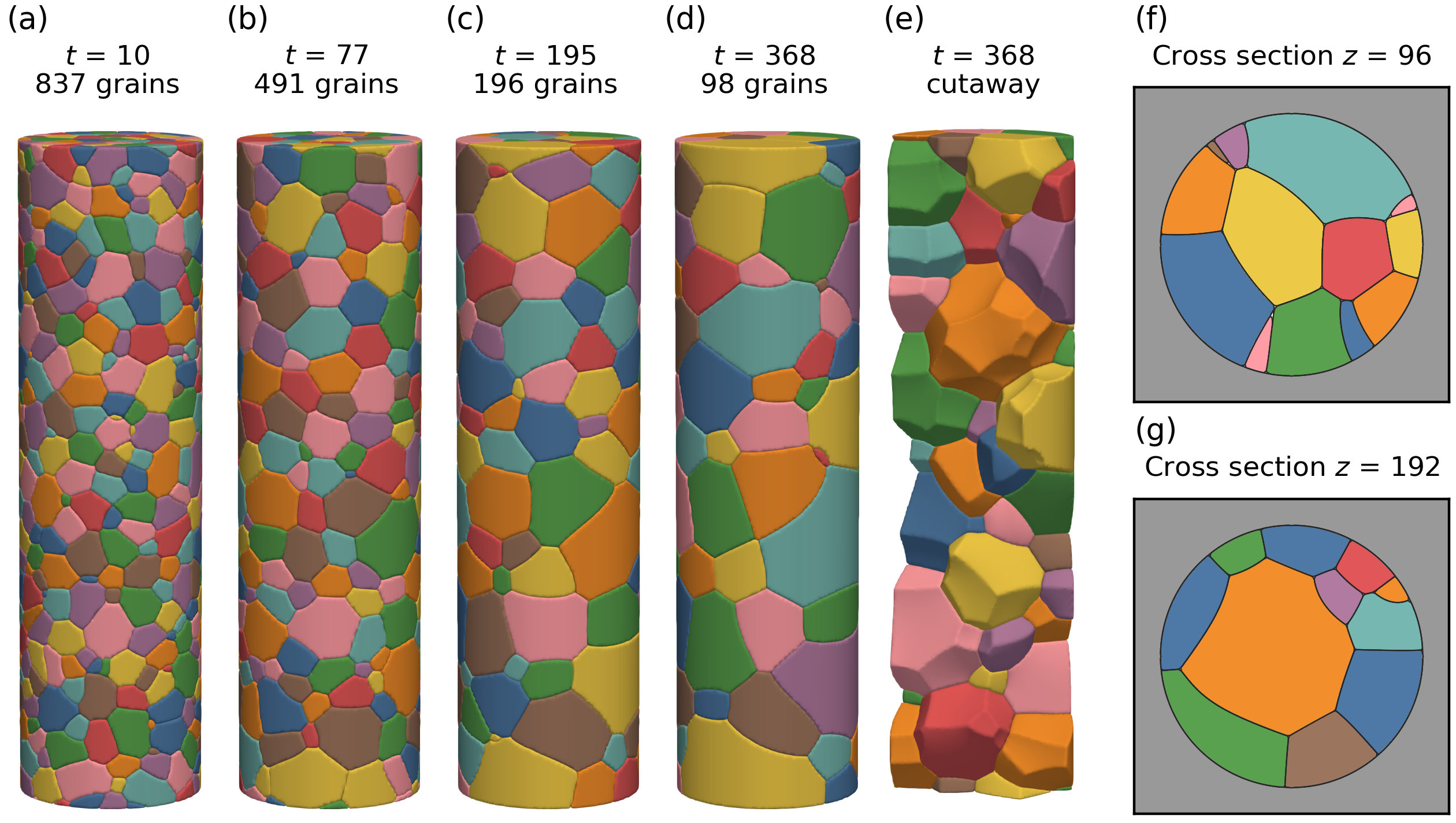}
	\caption{Grain growth in a wire of radius 40 on a $96 \times 96 \times 288$ grid, periodic along the wire axis. (a) to (d) The grains at four times, (e) the grains of the final state with centroids in one half of the wire and (f) and (g) two cross sections of the final state, with the immobile region in gray. The grain interiors are meshed by \texttt{mesh\_domain()} and colored so that neighboring grains differ, with the same colors in the 3D views and the cross sections.}
	\label{fig_geometry_wire}
\end{figure}

Fig.~\ref{fig_geometry_wire} shows the wire. Many of the initial grains are small fragments cut by the cylinder surface, and 150 of them vanish before $t = 10$. The run ends at $t = 368$ with 98 grains after 4420 time steps and 5.5 hours of wall time, with the number of fields growing from 31 to 39. As in 2D, the grains fill the cylinder without voids after every correction. In 24 cross sections of the final state, the GBs meet the cylinder with a median deviation from $90^{\circ}$ of $4.5^{\circ}$ and a 90th percentile of $14^{\circ}$, over 372 contacts measured as in 2D. Since the plane of a boundary that meets the cylinder at $90^{\circ}$ contains the surface normal, its trace in a cross section also meets the circle at $90^{\circ}$, so the angles measured in the cross sections are those of the boundaries in 3D. At the end of the run, the mean equivalent grain diameter is 30 grid spacings, well below the wire diameter of 80. Several grains still share each cross section and no bamboo structure, with single grains spanning the whole cross section, has formed yet.


\subsection{Example 7: microstructure evolution in temperature fields}\label{sect_ex_temperature}
Examples 1 to 4 verify the implementation against analytical solutions, while the present example demonstrates the coupling to temperature fields. The field solver and the dependence of the interface properties on the field are verified against exact solutions in the documentation of pyLSET, cf. Section~\ref{sect_field}. The coupling of the level set functions to a temperature field is illustrated by two cases on grids of $256\times128$ points, with a dimensionless temperature $T$ normalized by a reference temperature at which the interface mobility equals 1. In both cases the mobility follows the Arrhenius law $\mu = \exp(-Q_{\mu}(1/T - 1))$, where $Q_{\mu} = 10$ is the activation energy divided by the gas constant and the reference temperature, and the interface energy is 1.

\begin{figure}[tp!]
	\centering
	\includegraphics[width=\textwidth]{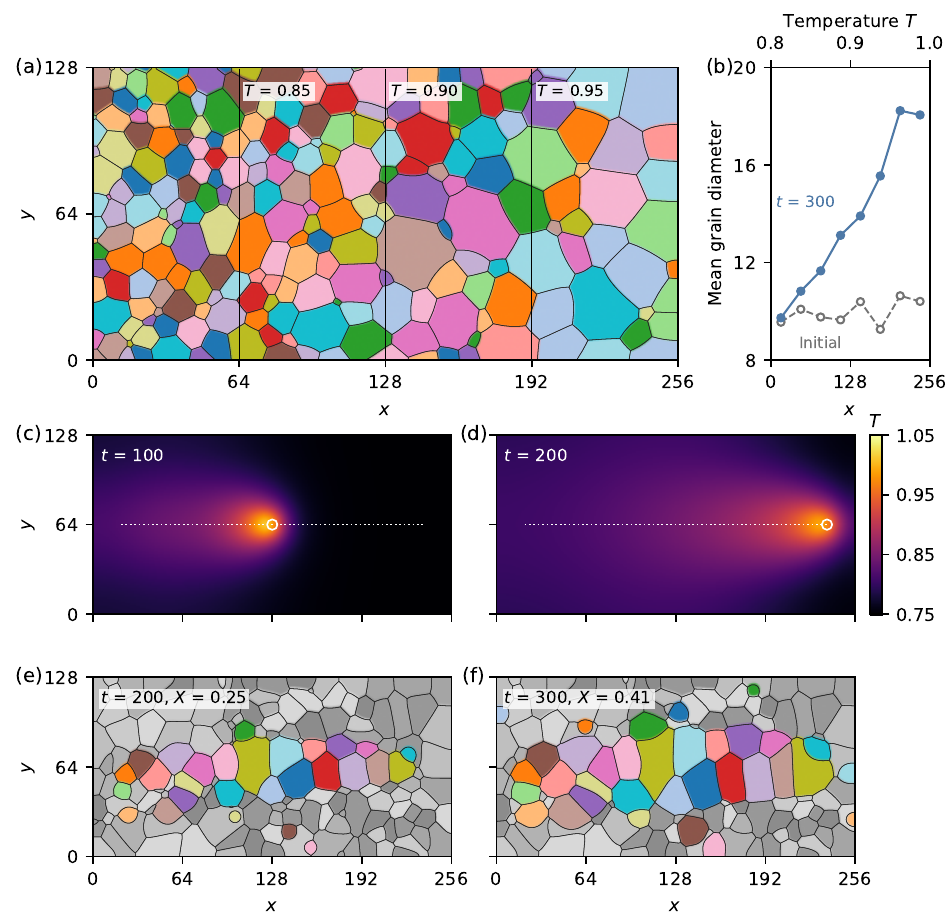}
	\caption{Microstructure evolution in temperature fields, Example 7. (a) Grains after growth to $t = 300$ in a steady temperature gradient from $T = 0.8$ at $x = 0$ to $T = 1$ at $x = 256$, with isotherms, and (b) the mean equivalent diameter of the grains in eight bands along $x$, with the temperature of the bands on the upper axis, at $t = 300$ and initially (dashed). (c, d) Temperature during scanning by a Gaussian heat source along the dotted line, with the position of the source marked by a circle, and (e, f) the microstructure, with deformed grains in gray and recrystallized grains in color, at the times $t$ indicated, where $X$ is the recrystallized area fraction. The source is switched off at $t = 200$.}
	\label{fig_temperature}
\end{figure}

In the first case, grain growth takes place in a steady temperature gradient. A Voronoi polycrystal of 400 grains has mirror boundaries along $x$ and periodic boundaries along $y$. The temperature is fixed at $T = 0.8$ on the face $x = 0$ and at $T = 1$ on the face $x = 256$, and since heat conduction is taken as fast compared with the GB motion, the field is solved for its steady state. The mobility is then 12 times lower on the cold face than on the hot face, and the time step follows the highest mobility. Fig.~\ref{fig_temperature}(a) shows the grains at $t = 300$ after 2391 time steps, which took 179~s on four CPU threads. A graded grain size has developed, and the mean equivalent diameter of the grains in bands along $x$, Fig.~\ref{fig_temperature}(b), increases from 9.7 grid spacings at the cold face to 18.1 grid spacings at the hot face, while the initial means of the bands were between 9.3 and 10.6 grid spacings. Near the cold face, where the mobility is lowest, the grains have thus hardly grown.

The second case concerns recrystallization of a deformed polycrystal during scanning by a heat source, as in local laser annealing \cite{Hallberg2017}. A polycrystal of 150 grains with the stored energy $E = 0.5$ has mirror boundaries on all faces and the initial temperature $T = 0.75$. The faces $y = 0$ and $y = 128$ exchange heat with the surroundings at $T = 0.75$ through a Robin condition with the transfer coefficient 0.05, and the faces normal to $x$ are insulated. A Gaussian source with the power 12 and the radius 12 at $1/e^{2}$ of its peak moves along $y = 64$ from $x = 20$ to $x = 236$ between $t = 0$ and $t = 200$ and is then switched off. The conductivity is 10 and the capacity 1, and the field is advanced with the backward Euler scheme after every cycle of 20 time steps. New grains, free of stored energy, nucleate as discs of radius 4 at random sites in the deformed grains with the rate $N_{0}\exp(-Q_{n}(1/T - 1))$ per unit area and time, where $N_{0} = 3\cdot10^{-3}$ and $Q_{n} = 30$, so that nucleation is confined to the hottest region. After each cycle, the number of nuclei is drawn from a Poisson distribution with the expected number for the cycle, their sites are drawn with probabilities proportional to the local rate, and they are added by \texttt{add\_domain()} where their discs lie entirely in deformed grains. Fig.~\ref{fig_temperature}(c) to (f) show the temperature and the microstructure. The peak temperature reached 1.022, 34 nuclei formed along the track of the source and the recrystallized fraction reached $X = 0.41$ at $t = 300$, after 1540 time steps and 173~s on four CPU threads. Behind the source, the temperature and with it the mobility fall, and the recrystallized grains stop growing, so that their size reflects the time they spent at high temperature. Both cases are part of the examples distributed with pyLSET.

\section{Concluding remarks}\label{sect_conclusions}
This paper presents pyLSET, an open-source Python package for 2D and 3D simulations of interface networks using one signed distance field per region. It combines local and anisotropic interface properties, stored energy driving forces, prescribed advection, immobile regions and scalar-field coupling. The examples verify curvature flow, unequal-energy junction motion, stored energy migration and advection against analytical solutions. They also demonstrate a single-GPU grain growth simulation with more than 30\,000 grains and coupling to steady and transient temperature fields.

Planned developments of pyLSET include a finite element discretization with adaptive meshing along the interfaces, held by the class \texttt{pylset\_mesh}, which would permit resolving junctions and regions of high curvature locally, cf. \cite{Bernacki2009,Hallberg2013c,Bernacki2024Kinetic}. Adaptive refinement of the Cartesian grid is another route to local resolution \cite{sethian1999level}. Contact angles other than $90^{\circ}$ at immobile surfaces, which arise when the energies of the mobile regions against an immobile phase differ, for example at coherent particles or at substrates with orientation-dependent interface energies, can be added by prescribing a nonzero normal derivative in the extension described in Section~\ref{sect_immobile}. Storing only the blocks near the interfaces, rather than each level set field on the full grid, would reduce the memory of the fields by a factor of about 2.5 for grains with a diameter of 20 grid spacings and by 6 or more for 40 grid spacings, and thereby permit grids of about $1024^{3}$ on a single GPU. As the block-restricted reinitialization shows, the gain would be in memory rather than in run time, and every operator of the time integration, correction, recoloring and initialization must then act on blocks. A semi-implicit scheme for curvature flow \cite{smereka2003semi,EsedogluRuuthTsai2010} would remove the parabolic time step restriction in eq.~\eqref{eq_dt}. For grain growth at the present resolutions, however, the time steps account for less than a quarter of the wall time, and the interval between reinitializations is limited by accuracy rather than by stability, so the gain would be limited. The stiffness form lowers the explicit time step by the ratio of the largest $\mu\gamma$ to the largest product of $\mu$ and the largest eigenvalue of $\bm{\Gamma}$, which for the cubic energy above is 0.80, 0.69 and 0.63 at $\varepsilon = 0.1$, 0.2 and 0.3, so smooth inclination dependence does not by itself call for an implicit scheme. Such a scheme becomes attractive for finer grids and for interface properties that vary by orders of magnitude between boundaries, where the fastest boundary sets the explicit time step.

\section{Data availability statement}
The source code, example scripts and input files used in this study are available in the public pyLSET repository on GitHub (\url{https://github.com/HHallb/pyLSET}). The version used here is \texttt{v0.0.2}, archived on Zenodo at \href{https://doi.org/10.5281/zenodo.24710963}{10.5281/zenodo.24710963}.

\section{Acknowledgment}\label{sect_ack}
This research was supported by a hardware grant from NVIDIA and used NVIDIA GPUs.

\small
\bibliography{pylset_manuscript}

@STRING(ACMSCG =  "ACM SIGGRAPH Comput. Graph.")

@STRING(ACMTG  =  "ACM Trans. Graph.")

@STRING(FNINF  =  "Front. Neuroinform.")

@STRING(TPAMI  =  "IEEE Trans. Pattern Anal. Mach. Intell.")

@STRING(JDG    =  "J. Differ. Geom.")

@STRING(MATS   =  "Materials")

@STRING(SIAMR  =  "SIAM Rev.")

@STRING(AM     =  "Acta Mater.")

@STRING(AMM    =  "Acta Metall. Mater.")

@STRING(AMe    =  "Acta Metall.")

@STRING(AP     = "Academic Press")

@STRING(CMS    =  "Comput. Mater. Sci.")

@STRING(IJNME  =  "Int. J. Numer. Meth. Eng.")

@STRING(JAP    =  "J. Appl. Phys.")

@STRING(JCHP   =  "J. Chem. Phys.")

@STRING(JCP    =  "J. Comput. Phys.")

@STRING(JRNBS  =  "J. Res. Natl. Bureau Stand.")

@STRING(JSC    =  "SIAM J. Sci. Comput.")

@STRING(JSCom  =  "J. Sci. Comput.")

@STRING(KEM    =  "Key Eng. Mat.")

@STRING(MD     =  "Mater. Design")

@STRING{MGH    = "McGraw-Hill"}

@STRING(MMTA   =  "Metall. Mater. Trans. A")

@STRING(MOC    =  "Math. Comput.")

@STRING(MPCPS  =  "Math. Proc. Camb. Philos. Soc.")

@STRING(MSME   =  "Modell. Simul. Mater. Sci. Eng.")

@STRING(PMS    =  "Prog. Mater. Sci.")

@STRING(PNAS   =  "PNAS")

@STRING(PRM    =  "Phys. Rev. Mater.")

@STRING(PRSA   =  "Proc. R. Soc. A")

@STRING(SJAM   =  "SIAM J. Appl. Math.")

@STRING(SJNA   =  "SIAM J. Numer. Anal.")

@STRING(SMa    =  "Scr. Mater.")

@STRING(SS     =  "Surf. Sci.")

@STRING(TAIMME =  "Trans. Am. Inst. Min. Met. Eng.")

@ARTICLE{Lazar2011,
   AUTHOR      =  {E. A. Lazar and J. K. Mason and R. D. MacPherson and D. J. Srolovitz},
   TITLE       =  {A more accurate three-dimensional grain growth algorithm},
   JOURNAL     =  AM,
   YEAR        =  {2011},
   VOLUME      =  {59},
   NUMBER      =  {17},
   PAGES       =  {6837--6847},
   DOI         =  {10.1016/j.actamat.2011.07.052}
}

@BOOK{sethian1999level,
   AUTHOR      =  {J. A. Sethian},
   TITLE       =  {Level {S}et {M}ethods and {F}ast {M}arching {M}ethods: {E}volving {I}nterfaces in {C}omputational {G}eometry, {F}luid {M}echanics, {C}omputer {V}ision, and {M}aterials {S}cience},
   EDITION     =  {2nd},
   SERIES      =  {Cambridge Monographs on Applied and Computational Mathematics},
   VOLUME      =  {3},
   PUBLISHER   =  {Cambridge University Press},
   ADDRESS     =  {Cambridge},
   YEAR        =  {1999},
   ISBN        =  {0-521-64557-3}
}

@BOOK{osher2003level,
   AUTHOR      =  {S. Osher and R. Fedkiw},
   TITLE       =  {Level {S}et {M}ethods and {D}ynamic {I}mplicit {S}urfaces},
   SERIES      =  {Applied Mathematical Sciences},
   VOLUME      =  {153},
   PUBLISHER   =  {Springer},
   ADDRESS     =  {New York},
   YEAR        =  {2003},
   ISBN        =  {0-387-95482-1},
   DOI         =  {10.1007/b98879}
}

@ARTICLE{Scholtes2016SRX,
   AUTHOR      =  {B. Scholtes and R. Boulais-Sinou and A. Settefrati and D. Pino Muñoz and I. Poitrault and A. Montouchet and N. Bozzolo and M. Bernacki},
   TITLE       =  {{3D} level set modeling of static recrystallization considering stored energy fields},
   JOURNAL     =  CMS,
   YEAR        =  {2016},
   VOLUME      =  {122},
   PAGES       =  {57--71},
   DOI         =  {10.1016/j.commatsci.2016.04.045}
}

@ARTICLE{Murgas2021,
   AUTHOR      =  {B. Murgas and S. Florez and N. Bozzolo and J. Fausty and M. Bernacki},
   TITLE       =  {Comparative {S}tudy and {L}imits of {D}ifferent {L}evel-{S}et {F}ormulations for the {M}odeling of {A}nisotropic {G}rain {G}rowth},
   JOURNAL     =  MATS,
   YEAR        =  {2021},
   VOLUME      =  {14},
   NUMBER      =  {14},
   PAGES       =  {3883},
   DOI         =  {10.3390/ma14143883}
}

@ARTICLE{LiBernacki2025,
   AUTHOR      =  {T. Li and M. Bernacki},
   TITLE       =  {An accurate and robust level-set formulation for multiple junction kinetics},
   JOURNAL     =  SMa,
   YEAR        =  {2025},
   VOLUME      =  {269},
   PAGES       =  {116904},
   DOI         =  {10.1016/j.scriptamat.2025.116904}
}

@ARTICLE{Miessen2017Highly,
   AUTHOR      =  {C. Mie{\ss}en and N. Velinov and G. Gottstein and L. A. Barrales-Mora},
   TITLE       =  {A highly efficient {3D} level-set grain growth algorithm tailored for {ccNUMA} architecture},
   JOURNAL     =  MSME,
   VOLUME      =  {25},
   NUMBER      =  {8},
   PAGES       =  {084002},
   YEAR        =  {2017},
   PUBLISHER   =  {IOP Publishing},
   DOI         =  {10.1088/1361-651x/aa8676}
}

@ARTICLE{Bernacki2024Kinetic,
   AUTHOR      =  {M. Bernacki},
   TITLE       =  {Kinetic equations and level-set approach for simulating solid-state microstructure evolutions at the mesoscopic scale: {S}tate of the art, limitations, and prospects},
   JOURNAL     =  PMS,
   VOLUME      =  {142},
   PAGES       =  {101224},
   YEAR        =  {2024},
   PUBLISHER   =  {Elsevier BV},
   DOI         =  {10.1016/j.pmatsci.2023.101224}
}

@INPROCEEDINGS{DeMicheli2019Digimu,
   AUTHOR      =  {P. O. De Micheli and L. Maire and D. Cardinaux and C. Moussa and N. Bozzolo and M. Bernacki},
   TITLE       =  {{DIGIMU}{\textregistered}: {F}ull field recrystallization simulations for optimization of multi-pass processes},
   BOOKTITLE   =  {PROCEEDINGS OF THE 22ND INTERNATIONAL ESAFORM CONFERENCE ON MATERIAL FORMING: ESAFORM 2019},
   VOLUME      =  {2113},
   PAGES       =  {040014},
   YEAR        =  {2019},
   PUBLISHER   =  {AIP Publishing},
   DOI         =  {10.1063/1.5112548}
}

@ARTICLE{Mitchell2008Flexible,
   AUTHOR      =  {I. M. Mitchell},
   TITLE       =  {The {F}lexible, {E}xtensible and {E}fficient {T}oolbox of {L}evel {S}et {M}ethods},
   JOURNAL     =  JSCom,
   VOLUME      =  {35},
   NUMBER      =  {2-3},
   PAGES       =  {300--329},
   YEAR        =  {2008},
   PUBLISHER   =  {Springer Science and Business Media LLC},
   DOI         =  {10.1007/s10915-007-9174-4}
}

@ARTICLE{McCormick2014Itk,
   AUTHOR      =  {M. McCormick and X. Liu and J. Jomier and C. Marion and L. Ibanez},
   TITLE       =  {{ITK}: enabling reproducible research and open science},
   JOURNAL     =  FNINF,
   VOLUME      =  {8},
   PAGES       =  {13},
   YEAR        =  {2014},
   DOI         =  {10.3389/fninf.2014.00013}
}

@ARTICLE{ZhangJ2018,
   AUTHOR      =  {J. Zhang and Y. Zhang and W. Ludwig and D. Rowenhorst and P. W. Voorhees and H. F. Poulsen},
   TITLE       =  {Three-dimensional grain growth in pure iron. {P}art {I}. statistics on the grain level},
   JOURNAL     =  AM,
   YEAR        =  {2018},
   VOLUME      =  {156},
   PAGES       =  {76--85},
   DOI         =  {10.1016/j.actamat.2018.06.021}
}

@ARTICLE{ZhangJ2020,
   AUTHOR      =  {J. Zhang and W. Ludwig and Y. Zhang and H. H. B. Sørensen and D. J. Rowenhorst and A. Yamanaka and P. W. Voorhees and H. F. Poulsen},
   TITLE       =  {Grain boundary mobilities in polycrystals},
   JOURNAL     =  AM,
   YEAR        =  {2020},
   VOLUME      =  {191},
   PAGES       =  {211--220},
   DOI         =  {10.1016/j.actamat.2020.03.044}
}

@ARTICLE{Peng2022Comparison,
   AUTHOR      =  {X. Peng and A. Bhattacharya and S. K. Naghibzadeh and D. Kinderlehrer and R. Suter and K. Dayal and G. S. Rohrer},
   TITLE       =  {Comparison of simulated and measured grain volume changes during grain growth},
   JOURNAL     =  PRM,
   VOLUME      =  {6},
   NUMBER      =  {3},
   PAGES       =  {033402},
   YEAR        =  {2022},
   PUBLISHER   =  {American Physical Society (APS)},
   DOI         =  {10.1103/physrevmaterials.6.033402}
}

@PHDTHESIS{scholtes2016phd,
   AUTHOR      =  {B. Scholtes},
   TITLE       =  {Development of an efficient level set framework for the full field modeling of recrystallization in {3D}},
   SCHOOL      =  {PSL Research University, prepared at MINES ParisTech, Centre de Mise en Forme des Mat{\'e}riaux (CEMEF)},
   YEAR        =  {2016}
}

@UNPUBLISHED{jaiswal2026hierarchical,
   AUTHOR      =  {S. Jaiswal and J. Hektor and S. Hall and H. Hallberg},
   TITLE       =  {Hierarchical level set representation of metal foams based on {X}-ray and diffraction contrast tomography data},
   NOTE        =  {Submitted manuscript, November 2026},
   YEAR        =  {2026}
}

@ARTICLE{evans1991motion,
   AUTHOR      =  {L. C. Evans and J. Spruck},
   TITLE       =  {Motion of level sets by mean curvature. {I}},
   JOURNAL     =  JDG,
   YEAR        =  {1991},
   VOLUME      =  {33},
   NUMBER      =  {3},
   PAGES       =  {635--681},
   DOI         =  {10.4310/jdg/1214446559}
}

@ARTICLE{Losasso2006,
   AUTHOR      =  {F. Losasso and T. Shinar and A. Selle and R. Fedkiw},
   TITLE       =  {Multiple interacting liquids},
   JOURNAL     =  ACMTG,
   YEAR        =  {2006},
   VOLUME      =  {25},
   NUMBER      =  {3},
   PAGES       =  {812--819},
   DOI         =  {10.1145/1141911.1141960}
}

@ARTICLE{EsedogluRuuthTsai2010,
   AUTHOR      =  {S. Esedoğlu and S. Ruuth and R. Tsai},
   TITLE       =  {Diffusion generated motion using signed distance functions},
   JOURNAL     =  JCP,
   YEAR        =  {2010},
   VOLUME      =  {229},
   NUMBER      =  {4},
   PAGES       =  {1017--1042},
   DOI         =  {10.1016/j.jcp.2009.10.002}
}

@ARTICLE{osher1991high,
   AUTHOR      =  {S. Osher and C.-W. Shu},
   TITLE       =  {High-order essentially nonoscillatory schemes for {H}amilton--{J}acobi equations},
   JOURNAL     =  SJNA,
   YEAR        =  {1991},
   VOLUME      =  {28},
   NUMBER      =  {4},
   PAGES       =  {907--922},
   DOI         =  {10.1137/0728049}
}

@ARTICLE{jiang2000weighted,
   AUTHOR      =  {G.-S. Jiang and D. Peng},
   TITLE       =  {Weighted {ENO} schemes for {H}amilton--{J}acobi equations},
   JOURNAL     =  JSC,
   YEAR        =  {2000},
   VOLUME      =  {21},
   NUMBER      =  {6},
   PAGES       =  {2126--2143},
   DOI         =  {10.1137/S106482759732455X}
}

@ARTICLE{borges2008improved,
   AUTHOR      =  {R. Borges and M. Carmona and B. Costa and W. S. Don},
   TITLE       =  {An improved weighted essentially non-oscillatory scheme for hyperbolic conservation laws},
   JOURNAL     =  JCP,
   YEAR        =  {2008},
   VOLUME      =  {227},
   NUMBER      =  {6},
   PAGES       =  {3191--3211},
   DOI         =  {10.1016/j.jcp.2007.11.038}
}

@ARTICLE{gottlieb2001strong,
   AUTHOR      =  {S. Gottlieb and C.-W. Shu and E. Tadmor},
   TITLE       =  {Strong stability-preserving high-order time discretization methods},
   JOURNAL     =  SIAMR,
   YEAR        =  {2001},
   VOLUME      =  {43},
   NUMBER      =  {1},
   PAGES       =  {89--112},
   DOI         =  {10.1137/S003614450036757X}
}

@ARTICLE{duchene2008second,
   AUTHOR      =  {A. du Ch{\'e}n{\'e} and C. Min and F. Gibou},
   TITLE       =  {Second-order accurate computation of curvatures in a level set framework using novel high-order reinitialization schemes},
   JOURNAL     =  JSCom,
   YEAR        =  {2008},
   VOLUME      =  {35},
   NUMBER      =  {2--3},
   PAGES       =  {114--131},
   DOI         =  {10.1007/s10915-007-9177-1}
}

@ARTICLE{sethian1996fast,
   AUTHOR      =  {J. A. Sethian},
   TITLE       =  {A fast marching level set method for monotonically advancing fronts},
   JOURNAL     =  PNAS,
   YEAR        =  {1996},
   VOLUME      =  {93},
   NUMBER      =  {4},
   PAGES       =  {1591--1595},
   DOI         =  {10.1073/pnas.93.4.1591}
}

@ARTICLE{Detrixhe2013,
   AUTHOR      =  {M. Detrixhe and F. Gibou and C. Min},
   TITLE       =  {A parallel fast sweeping method for the {E}ikonal equation},
   JOURNAL     =  JCP,
   YEAR        =  {2013},
   VOLUME      =  {237},
   PAGES       =  {46--55},
   DOI         =  {10.1016/j.jcp.2012.11.042}
}

@ARTICLE{Scholtes2015Advances,
   AUTHOR      =  {B. Scholtes and M. Shakoor and N. Bozzolo and P.-O. Bouchard and A. Settefrati and M. Bernacki},
   TITLE       =  {Advances in {L}evel-{S}et {M}odeling of {R}ecrystallization at the {P}olycrystal {S}cale - {D}evelopment of the {D}igi-$\mu$ {S}oftware},
   JOURNAL     =  KEM,
   VOLUME      =  {651-653},
   PAGES       =  {617--623},
   YEAR        =  {2015},
   PUBLISHER   =  {Trans Tech Publications, Ltd.},
   DOI         =  {10.4028/www.scientific.net/kem.651-653.617}
}

@ARTICLE{malladi1995shape,
   AUTHOR      =  {R. Malladi and J. A. Sethian and B. C. Vemuri},
   TITLE       =  {Shape modeling with front propagation: {A} level set approach},
   JOURNAL     =  TPAMI,
   YEAR        =  {1995},
   VOLUME      =  {17},
   NUMBER      =  {2},
   PAGES       =  {158--175},
   DOI         =  {10.1109/34.368173}
}

@INPROCEEDINGS{RongTan2006,
   AUTHOR      =  {G. Rong and T.-S. Tan},
   TITLE       =  {Jump flooding in {GPU} with applications to {V}oronoi diagram and distance transform},
   BOOKTITLE   =  {Proceedings of the 2006 Symposium on Interactive 3D Graphics and Games (SI3D '06)},
   YEAR        =  {2006},
   PAGES       =  {109--116},
   DOI         =  {10.1145/1111411.1111431}
}

@ARTICLE{Maurer2003,
   AUTHOR      =  {C. R. Maurer and R. Qi and V. Raghavan},
   TITLE       =  {A linear time algorithm for computing exact {E}uclidean distance transforms of binary images in arbitrary dimensions},
   JOURNAL     =  TPAMI,
   YEAR        =  {2003},
   VOLUME      =  {25},
   NUMBER      =  {2},
   PAGES       =  {265--270},
   DOI         =  {10.1109/TPAMI.2003.1177156}
}

@ARTICLE{zalesak1979fully,
   AUTHOR      =  {S. T. Zalesak},
   TITLE       =  {Fully multidimensional flux-corrected transport algorithms for fluids},
   JOURNAL     =  JCP,
   YEAR        =  {1979},
   VOLUME      =  {31},
   NUMBER      =  {3},
   PAGES       =  {335--362},
   DOI         =  {10.1016/0021-9991(79)90051-2}
}

@ARTICLE{enright2002hybrid,
   AUTHOR      =  {D. Enright and R. Fedkiw and J. Ferziger and I. Mitchell},
   TITLE       =  {A hybrid particle level set method for improved interface capturing},
   JOURNAL     =  JCP,
   YEAR        =  {2002},
   VOLUME      =  {183},
   NUMBER      =  {1},
   PAGES       =  {83--116},
   DOI         =  {10.1006/jcph.2002.7166}
}

@ARTICLE{smereka2003semi,
   AUTHOR      =  {P. Smereka},
   TITLE       =  {Semi-implicit level set methods for curvature and surface diffusion motion},
   JOURNAL     =  JSCom,
   YEAR        =  {2003},
   VOLUME      =  {19},
   NUMBER      =  {1--3},
   PAGES       =  {439--456},
   DOI         =  {10.1023/A:1025324613450}
}

@INPROCEEDINGS{paszke2019pytorch,
   AUTHOR      =  {A. Paszke and S. Gross and F. Massa and A. Lerer and J. Bradbury and G. Chanan and T. Killeen and Z. Lin and N. Gimelshein and L. Antiga and A. Desmaison and A. K{\"o}pf and E. Yang and Z. DeVito and M. Raison and A. Tejani and S. Chilamkurthy and B. Steiner and L. Fang and J. Bai and S. Chintala},
   TITLE       =  {{PyTorch}: {A}n imperative style, high-performance deep learning library},
   BOOKTITLE   =  {Advances in Neural Information Processing Systems 32},
   PAGES       =  {8024--8035},
   YEAR        =  {2019}
}

@INPROCEEDINGS{ansel2024pytorch,
   AUTHOR      =  {J. Ansel and others},
   TITLE       =  {{PyTorch} 2: {F}aster machine learning through dynamic {P}ython bytecode transformation and graph compilation},
   BOOKTITLE   =  {Proceedings of the 29th ACM International Conference on Architectural Support for Programming Languages and Operating Systems, Volume 2},
   PAGES       =  {929--947},
   PUBLISHER   =  {ACM},
   YEAR        =  {2024},
   DOI         =  {10.1145/3620665.3640366}
}

@ARTICLE{chirayutthanasak2024universal,
   AUTHOR      =  {O. Chirayutthanasak and R. Sarochawikasit and S. Khongpia and T. Okita and S. Dangtip and G. S. Rohrer and S. Ratanaphan},
   TITLE       =  {Universal function for grain boundary energies in bcc metals},
   JOURNAL     =  SMa,
   VOLUME      =  {240},
   PAGES       =  {115821},
   YEAR        =  {2024},
   DOI         =  {10.1016/j.scriptamat.2023.115821}
}

@ARTICLE{lorensen1987marching,
   AUTHOR      =  {W. E. Lorensen and H. E. Cline},
   TITLE       =  {Marching cubes: {A} high resolution {3D} surface construction algorithm},
   JOURNAL     =  ACMSCG,
   YEAR        =  {1987},
   VOLUME      =  {21},
   NUMBER      =  {4},
   PAGES       =  {163--169},
   DOI         =  {10.1145/37402.37422}
}

@ARTICLE{Anderson1984,
   AUTHOR      = {M. P. Anderson and D. J. Srolovitz and G. S. Grest and P. S. Sahni},
   TITLE       = {Computer simulation of grain growth -- {I}. {K}inetics},
   JOURNAL     = AMM,
   VOLUME      = {32},
   PAGES       = {783--791},
   YEAR        = {1984}
}

@ARTICLE{Avrami1939,
   AUTHOR      =  {M. Avrami},
   TITLE       =  {Kinetics of Phase Change, {I}. {G}eneral Theory},
   JOURNAL     =  JCHP,
   VOLUME      =  {7},
   PAGES       =  {1103--1112},
   YEAR        =  {1939}
}

@ARTICLE{Bernacki2008,
   AUTHOR      =  {M. Bernacki and Y. Chastel and T. Coupez and R. E. Log\'{e}},
   TITLE       =  {Level set framework for the numerical modelling of primary recrystallization in polycrystalline materials},
   JOURNAL     =  SMa,
   VOLUME      =  {58},
   PAGES       =  {1129--1132},
   YEAR        =  {2008}
}

@ARTICLE{Bernacki2009,
   AUTHOR      =  {M. Bernacki and H. Resk and T. Coupez and R. E. Log\'{e}},
   TITLE       =  {Finite element model of primary recrystallization in polycrystalline aggregates using a level set framework},
   JOURNAL     =  MSME,
   VOLUME      =  {17},
   PAGES       =  {1--22},
   YEAR        =  {2009}
}

@ARTICLE{Bernacki2011,
   AUTHOR      =  {M. Bernacki and R.E. Log\'{e} and T. Coupez},
   TITLE       =  {Level set framework for the finite-element modelling of recrystallization and grain growth in polycrystalline materials},
   JOURNAL     =  SMa,
   VOLUME      =  {64},
   PAGES       =  {525--528},
   YEAR        =  {2011}
}

@ARTICLE{Bhattacharya2021,
	TITLE       = {Grain boundary velocity and curvature are not correlated in {N}i polycrystals},
	AUTHOR      = {A. Bhattacharya and Y.-F. Shen and C. M. Hefferan and S. F. Li and J. Lind and R. M. Suter and C. E. Krill III and G. S. Rohrer},
	JOURNAL     = {Science},
	VOLUME      = {374},
	NUMBER      = {6564},
	PAGES       = {189--193},
	YEAR        = {2021}
}

@ARTICLE{Bulatov2014,
 TITLE         = {Grain boundary energy function for fcc metals},
 AUTHOR        = {V. V. Bulatov and B. W. Reed and M. Kumar},
 JOURNAL       = AM,
 VOLUME        = {65},
 PAGES         = {161--175},
 YEAR          = {2014}
}

@ARTICLE{Cahn1974,
   AUTHOR      = {J. W. Cahn and D. W. Hoffman},
   TITLE       = {A vector thermodynamics for anisotropic systems -- {II}. {C}urved and faceted surfaces},
   JOURNAL     = AMe,
   VOLUME      = {22},
   PAGES       = {1205--1214},
   YEAR        = {1974}
}

@ARTICLE{CrankNicolson1947,
   AUTHOR      =  {J. Crank and P. Nicolson},
   TITLE       =  {A practical method for numerical evaluation of solutions of partial differential
                   equations of the heat-conduction type},
   JOURNAL     =  MPCPS,
   VOLUME      =  {43},
   NUMBER      =  {1},
   PAGES       =  {50--67},
   YEAR        =  {1947},
   DOI         =  {10.1017/S0305004100023197}
}

@ARTICLE{Elsey2009,
   AUTHOR      = {M. Elsey and S. Esedo$\bar{\mathrm{g}}$lu and P. Smereka},
   TITLE       = {Diffusion generated motion for grain growth in two and three dimensions},
   JOURNAL     = JCP,
   VOLUME      = {228},
   PAGES       = {8015--8033},
   YEAR        = {2009}
}

@ARTICLE{Elsey2011b,
   AUTHOR      =  {M. Elsey and S. Esedoglu and P. Smereka},
   TITLE       =  {Large-scale simulation of normal grain growth via diffusion-generated motion},
   JOURNAL     =  PRSA,
   VOLUME      =  {467},
   PAGES       =  {381-401},
   YEAR        =  {2011}
}

@ARTICLE{Fausty2018,
   AUTHOR      =  {J. Fausty and N. Bozzolo and D. Pino Mu{~n}oz and M. Bernacki},
   TITLE       =  {A novel level-set finite element formulation for grain growth with heterogeneous
                   grain boundary energies},
   JOURNAL     =  MD,
   VOLUME      =  {160},
   PAGES       =  {578--590},
   DOI         =  {https://doi.org/10.1016/j.matdes.2018.09.050},
   YEAR        =  {2018}
}

@ARTICLE{Garcke1999,
   AUTHOR      =  {H. Garcke and B. Nestler and B. Stoth},
   TITLE       =  {A multiphase field concept: {N}umerical simulations of moving phase boundaries and multiple junctions},
   JOURNAL     =  SJAM,
   VOLUME      =  {60},
   NUMBER      =  {1},
   PAGES       =  {295-315},
   YEAR        =  {1999}
}

@ARTICLE{Geuzaine2009,
   AUTHOR      = {C. Geuzaine and J.-F. Remacle},
   TITLE       = {Gmsh: a three-dimensional finite element mesh generator with built-in pre- and post-processing facilities},
   JOURNAL     = IJNME,
   VOLUME      = {79},
   NUMBER      = {11},
   PAGES       = {1309-1331},
   YEAR        = {2009}
}

@ARTICLE{Hallberg2013c,
   AUTHOR      =  {H. Hallberg},
   TITLE       =  {A modified level set approach to 2{D} modeling of dynamic recrystallization},
   JOURNAL     =  MSME,
   VOLUME      =  {21},
   NUMBER      =  {8},
   PAGES       =  {085012},
   YEAR        =  {2013},
   xxDOI         =  {10.1088/0965-0393/21/8/085012}
}

@ARTICLE{Hallberg2014b,
   AUTHOR      =  {H. Hallberg},
   TITLE       =  {Influence of anisotropic grain boundary properties on the evolution of grain boundary character distribution during grain growth - {A} 2{D} level set study},
   JOURNAL     =  MSME,
   VOLUME      =  {22},
   NUMBER      =  {8},
   PAGES       =  {085005},
   YEAR        =  {2014},
   xxDOI         =  {10.1088/0965-0393/22/8/085005}
}

@ARTICLE{Hallberg2017,
   AUTHOR      =  {H. Hallberg and F. Adamski and S. Ba{\"i}z and O. Castelnau},
   TITLE       =  {Microstructure and property modifications of cold rolled {IF} steel by local laser annealing},
   JOURNAL     =  MMTA,
   VOLUME      =  {48},
   NUMBER      =  {10},
   PAGES       =  {4786--4802},
   YEAR        =  {2017},
   DOI         =  {10.1007/s11661-017-4210-y}
}

@ARTICLE{Hallberg2019,
   TITLE       =  {Modeling of grain growth under fully anisotropic grain boundary energy},
   AUTHOR      =  {H. Hallberg and V. V. Bulatov},
   JOURNAL     =  MSME,
   VOLUME      =  {27},
   NUMBER      =  {4},
   PAGES       =  {045002},
   YEAR        =  {2019}
}

@INCOLLECTION{Herring1951,
   AUTHOR      = {C. Herring},
   TITLE       = {Surface tension as a motivation for sintering},
   EDITOR      = {W. E. Kingston},
   PAGES       = {143--179},
   BOOKTITLE   = {The physics of powder metallurgy},
   PUBLISHER   = MGH,
   ADDRESS     = {New York},
   YEAR        = {1951}
}

@ARTICLE{HestenesStiefel1952,
   AUTHOR      =  {M. R. Hestenes and E. Stiefel},
   TITLE       =  {Methods of conjugate gradients for solving linear systems},
   JOURNAL     =  JRNBS,
   VOLUME      =  {49},
   NUMBER      =  {6},
   PAGES       =  {409--436},
   YEAR        =  {1952},
   DOI         =  {10.6028/jres.049.044}
}

@ARTICLE{Hillert1965,
   AUTHOR      = {M. Hillert},
   TITLE       = {On the theory of normal and abnormal grain growth},
   JOURNAL     = AMe,
   VOLUME      = {13},
   PAGES       = {227--238},
   YEAR        = {1965}
}

@ARTICLE{Hoffman1972,
   AUTHOR      = {D. W. Hoffman and J. W. Cahn},
   TITLE       = {A vector thermodynamics for anisotropic systems -- {I}. {F}undamentals and application to plane surface junctions},
   JOURNAL     = SS,
   VOLUME      = {31},
   PAGES       = {368--388},
   YEAR        = {1972}
}

@ARTICLE{Johnson1939,
   AUTHOR      =  {W. A. Johnson and R. F. Mehl},
   TITLE       =  {Reaction Kinetics in Processes of Nucleation and Growth},
   JOURNAL     =  TAIMME,
   VOLUME      =  {135},
   PAGES       =  {416--458},
   YEAR        =  {1939}
}

@ARTICLE{Kolmogorov1937,
   AUTHOR      =  {A. N. Kolmogorov},
   TITLE       =  {On the statistical theory of the crystallization of metals},
   JOURNAL     =  {Bull. Acad. Sci. USSR Math. Ser.},
   VOLUME      =  {1},
   PAGES       =  {355--359},
   YEAR        =  {1937}
}

@ARTICLE{Krill2002,
   AUTHOR      = {C.E. Krill and L.-Q. Chen},
   TITLE       = {Computer simulation of 3-{D} grain growth using a phase-field model},
   JOURNAL     = AM,
   VOLUME      = {50},
   PAGES       = {3057-3073},
   YEAR        = {2002}
}

@MISC{Linda2026,
   AUTHOR      = {A. Linda and D. Raabe},
   TITLE       = {A general sharp-interface simulation framework for microstructure evolution},
   YEAR        = {2026},
   NOTE        = {arXiv preprint 2611.04582},
   HOWPUBLISHED = {\url{https://arxiv.org/abs/2611.04582}}
}

@ARTICLE{Merriman1994,
   AUTHOR      =  {B. Merriman and J. K. Bence and S. J. Osher},
   TITLE       =  {Motion of Multiple Junctions: {A} Level Set Approach},
   JOURNAL     =  JCP,
   VOLUME      =  {112},
   PAGES       =  {334--363},
   YEAR        =  {1994}
}

@ARTICLE{Miessen2015,
   AUTHOR      =  {C. Mie{\ss}en and M. Liesenjohann and L. A. Barrales-Mora and L. S. Shvindlerman and G. Gottstein},
   TITLE       =  {An advanced level set approach to grain growth - {A}ccounting for grain
                   boundary anisotropy and finite triple junction mobility},
   JOURNAL     =  AM,
   VOLUME      =  {99},
   PAGES       =  {39--48},
   YEAR        =  {2015}
}

@ARTICLE{Miyoshi2017,
   AUTHOR      =  {E. Miyoshi and T. Takaki and M. Ohno and Y. Shibuta and S. Sakane and T. Shimokawabe and T. Aoki},
   TITLE       =  {Ultra-large-scale phase-field simulation study of ideal grain growth},
   JOURNAL     =  {Nature (NPJ) Computational Materials},
   VOLUME      =  {3},
   PAGES       =  {1--6},
   YEAR        =  {2017}
}

@ARTICLE{Mullins1956,
   AUTHOR      =  {W. W. Mullins},
   TITLE       =  {Two-Dimensional Motion of Idealized Grain Boundaries},
   JOURNAL     =  JAP,
   VOLUME      =  {27},
   NUMBER      =  {8},
   PAGES       =  {900--904},
   YEAR        =  {1956}
}

@ARTICLE{Osher1988,
   AUTHOR      =  {S. Osher and J.A. Sethian},
   TITLE       =  {Fronts propagating with curvature dependent speed: {A}lgorithms based on {H}amilton-{J}acobi formulations},
   JOURNAL     =  JCP,
   VOLUME      =  {79},
   PAGES       =  {12--49},
   YEAR        =  {1988}
}

@ARTICLE{Russo2000,
   AUTHOR      =  {G. Russo and P. Smereka},
   TITLE       =  {A Remark on Computing Distance Functions},
   JOURNAL     =  JCP,
   VOLUME      =  {163},
   PAGES       =  {51--67},
   YEAR        =  {2000}
}

@ARTICLE{Sussman1994,
   AUTHOR      = {M. Sussman and P. Smereka and S. Osher},
   TITLE       = {A level set approach for computing solutions to incompressible two-phase flows},
   JOURNAL     = JCP,
   VOLUME      = {114},
   PAGES       = {146--159},
   YEAR        = {1994}
}

@ARTICLE{Taylor1992,
   AUTHOR      =  {J. E. Taylor and J. W. Cahn and C. A. Handwerker},
   TITLE       =  {{I} -- {G}eometric models of crystal growth},
   JOURNAL     =  AMM,
   VOLUME      =  {40},
   NUMBER      =  {7},
   PAGES       =  {1443--1474},
   YEAR        =  {1992}
}

@BOOK{Trottenberg2001,
   AUTHOR      =  {U. Trottenberg and C. W. Oosterlee and A. Sch{\"u}ller},
   TITLE       =  {Multigrid},
   PUBLISHER   =  AP,
   ADDRESS     =  {London},
   YEAR        =  {2001}
}

@ARTICLE{Zhao1996,
   AUTHOR      =  {H.-K. Zhao and T. Chan and B. Merriman and S. Osher},
   TITLE       =  {A Variational Level Set Approach to Multiphase Motion},
   JOURNAL     =  JCP,
   VOLUME      =  {127},
   PAGES       =  {179--195},
   YEAR        =  {1996}
}

@ARTICLE{Zhao2004b,
   AUTHOR      =  {H. Zhao},
   TITLE       =  {A fast sweeping method for {E}ikonal equations},
   JOURNAL     =  MOC,
   VOLUME      =  {74},
   NUMBER      =  {250},
   PAGES       =  {603--627},
   YEAR        =  {2004}
}

@ARTICLE{pyPFC,
   AUTHOR      = {H. Hallberg and K. H. Blixt},
   TITLE       = {{pyPFC}: an open-source {P}ython package for phase field crystal simulations},
   JOURNAL     =  MSME,
   VOLUME      =  {34},
   NUMBER      =  {1},
   PAGES       =  {015004},
   YEAR        =  {2026},
}
\normalsize

\end{document}